\documentclass[a4paper, amsfonts, amssymb, amsmath, reprint, showkeys, nofootinbib, twoside,notitlepage,onecolumn, superscriptaddress]{revtex4-1}

\usepackage{amsmath,amstext}
\usepackage[T1]{fontenc}
\usepackage{amssymb}
\usepackage{graphicx}
\usepackage{ae,aecompl}

\DeclareFontFamily{OT1}{pzc}{}
\DeclareFontShape{OT1}{pzc}{m}{it}{<-> s * [1.10] pzcmi7t}{}
\DeclareMathAlphabet{\mathpzc}{OT1}{pzc}{m}{it}

\usepackage{hyperref}
\usepackage{amsmath}
\usepackage{amssymb}
\usepackage{mathtools}
\usepackage{bm}
\usepackage{cleveref}
\usepackage{tensor}
\usepackage{braket}
\usepackage{enumitem}
\usepackage{mhchem}
\usepackage{amsthm}
\usepackage{nccmath}
\usepackage{mathrsfs}
\usepackage{color}

\newcommand{\V}{{\mathbb{V}}}
\newcommand{\fFD}{f_{\textup{FD}}}

\newcommand{\PN}{{\mathbb{P}}}
\newcommand{\s}{{\mathbb{H}}}
\newcommand{\Sn}{{\mathbb{S}}}

\def\be{\begin{equation}}
\def\ee{\end{equation}}
\def\beq{\begin{eqnarray}}
\def\eeq{\end{eqnarray}}

\theoremstyle{definition}

\theoremstyle{theorem}
\newtheorem{theorem}{Theorem}

\theoremstyle{corollary}

\begin{document}
\title{Hydrodynamic Universality Classes in Non-Normal Kinetic Theory}

\author{Lorenzo Gavassino}
\affiliation{Department of Applied Mathematics and Theoretical Physics,
University of Cambridge, Wilberforce Road,
Cambridge CB3 0WA, United Kingdom}

\author{Zhi-Li Zhou}
\affiliation{Illinois Center for Advanced Studies of the Universe\\
Department of Physics, University of Illinois  Urbana-Champaign,
Urbana, IL 61801, USA}

\author{Jorge Noronha}
\affiliation{Illinois Center for Advanced Studies of the Universe\\
Department of Physics, University of Illinois  Urbana-Champaign,
Urbana, IL 61801, USA}

\begin{abstract}
Near equilibrium, thermodynamic consistency endows the local linearized dynamics with a natural decomposition into two contributions: an irreversible part that drives relaxation and a reversible part that generates norm-preserving evolution. We investigate how the noncommutativity of these two contributions (a hallmark of non-normality) fundamentally reshapes hydrodynamics. First, we uncover the phenomenon of \emph{hidden gaplessness}: every finite-dimensional truncation has the same relaxation gap, yet gapless non-hydrodynamic modes emerge in the infinite-dimensional limit. Keeping this gapless relaxation operator fixed and changing only the current coupling, we obtain distinct hydrodynamic universality classes, including diffusive, superdiffusive, and subdiffusive transport. Next, we prove that, for uniformly bounded relaxation dynamics, the second moment satisfies
$\langle x^2(t)\rangle=2\mathfrak{D}t+\mathcal{O}(1)$
whenever the pseudospectral gap is strictly positive, thereby ruling out unbounded anomalous spreading. We further show that, as the number of non-hydrodynamic degrees of freedom increases, non-normality can produce arbitrarily large diffusivity at fixed relaxation gap, and derive the optimal upper bound. Conversely, the diffusivity can tend to zero even while the relaxation gap remains finite, with a quartic hydrodynamic mode persisting and the second spatial moment remaining bounded. Taken together, our results demonstrate that the infrared structure of the memory kernel determines hydrodynamic universality classes, and that non-normality can dramatically reshape the memory kernel, leading to hydrodynamic behavior that is qualitatively distinct from those of normal systems.

\end{abstract}

\maketitle

\setcounter{tocdepth}{2}
\tableofcontents

\section{Introduction}
\label{sec:introduction}

Kinetic theory is one of the most versatile frameworks for describing the near-equilibrium dynamics of many-body systems. A broad class of microscopic quantum and classical models admits, in near-equilibrium regimes, a linearized streaming-plus-relaxation description \cite{Wang_2025, Giorgini_2008, Fujii_2021, F_rst_2013, Friedman_2020, Lukkarinen_2008, Coppola_2025, Spohn_2006, erdos1999linearboltzmannequationweak, Fritz_2008, M_ller_2008, Bronold_2004, Arnold_2003}. Despite the diversity of the underlying microscopic physics, all these descriptions share a universal structure. Indeed, it has been repeatedly shown \cite{GavassinoSymmetric2022nff,GavassinoUniveraalityI2023odx,GavassinoDisturbing:2026klp,GavassinoLorentzian:2026seq} that the dynamics of a large class of kinetic-like models linearized around equilibrium can be expressed in the following Onsager-normalized form:
\begin{equation}\label{eq:kinetic}
(\partial_t+\V\partial_x)\Psi=-\s\Psi\,,
\end{equation}
where $\Psi(x^\mu)$ is a vector in a Hilbert space $\mathcal{H}$ of microscopic perturbations at $x^\mu$, $\s$ is the local relaxation operator, and $\V$ is the streaming operator describing spatial transport. The inner product on $\mathcal{H}$ is chosen so that $\frac{1}{2}\|\Psi\|^2$ coincides with the quadratic free-energy density of the perturbation. In this representation, thermodynamic stability requires $\s$ to be accretive (i.e. $\s+\s^\dagger\geq 0$). Microcausality and the existence of a local free-energy current require $\V$ to be self-adjoint and bounded, with $\|\V\|\leq 1$.\footnote{The same structure applies to non-relativistic systems, the only difference being that $\V$ is no longer constrained by the speed of light. Whenever $\V$ remains bounded (e.g. because quasiparticle group velocities are bounded by the band structure of a lattice), all the results of this work that are expressed in terms of $w=\|\V\|$ remain valid, with $w$ playing the role of the maximal speed of information.}

In conventional kinetic theory, the relaxation operator $\s$ is also self-adjoint as a consequence of Onsager reciprocity \cite{Onsager_1931, Onsager_Casimir}. This is because the microscopic distribution function is typically even under the combined action of parity and time reversal (PT). When all dynamical variables have the same PT parity, Onsager's symmetry relations imply that the relaxation matrix is symmetric in the entropy inner product, so that $\s=\s^\dagger$. This property plays an important role in the study of quasinormal spectra and hydrodynamic emergence \cite{GavassinoConvergence:2024xwf,GavassinoDiamond:2026fgz,GavassinoQuasiHydro:2026ykg,GavassinoLorentzian:2026seq}. In particular, Hermiticity allows one to rigorously establish the existence, convergence, and dominance of hydrodynamics within the infrared spectral range $|\omega|+w|k|<\tau^{-1}$ (where $\tau^{-1}$ is the relaxation gap and $w$ is the maximal speed of information), as well as to establish bounds on all transport coefficients in terms of $\tau$ and $w$. The underlying reason is that the eigenvectors of the self-adjoint operator $\s$ form an orthonormal basis, so that every non-hydrodynamic perturbation can be decomposed into independent modes, each of which decays at the rate determined by its eigenvalue. The spectrum of $\s$ thus encodes the full relaxation dynamics.

However, not every system admitting a description of the form \eqref{eq:kinetic} has a self-adjoint relaxation operator. Even so, the equations often retain the form \eqref{eq:kinetic}, where the streaming operator $\V$ remains self-adjoint \cite{GavassinoUniveraalityI2023odx} while the relaxation operator becomes generically non-normal, i.e., $[\s,\s^\dagger]\neq 0$. Such non-normality is widespread in many-body systems \cite{PhysRevLett.127.070402, Kwon_2005, Leli_vre_2013, PhysRevX.11.031003, Are_n_2024, RevModPhys.49.435, PhysRevE.56.6620, PhysRevE.56.6633, PhysRevLett.125.230604, PhysRevD.109.064068}, and typically signals the coexistence of reversible and irreversible dynamics: upon linearization, the two contributions are described by anti-self-adjoint and self-adjoint operators, respectively, in an inner product, and these operators generally do not commute. A particularly transparent realization of this mechanism follows from Onsager-Casimir reciprocity. In a PT-invariant equilibrium state, reversible couplings between dynamical variables of opposite PT parity are antisymmetric in the Onsager inner product. When such couplings mix different dissipation channels, they generally fail to commute with the dissipative part, which gives rise to non-normal relaxation \cite{GavassinoNonHydro2022}. There is also a more general motivation for considering non-normal relaxation operators $\s$. As shown by Serantes\footnote{This result was communicated to one of us (L.G.) by Serantes before Ref.\ \cite{serantes2026rigorousboundstransporthydrodynamic} came out.}, any causal and covariantly stable linearized theory with finitely many degrees of freedom can be recast, for spectral purposes, in the form \eqref{eq:kinetic}, with $\V$ self-adjoint and $\|\V\|\leq 1$, but with $\s$ generally non-normal, see \cite{serantes2026rigorousboundstransporthydrodynamic}. A concrete example is provided by the sound channel of conformal Bemfica--Disconzi--Noronha--Kovtun hydrodynamics \cite{Bemfica:2017wps, Kovtun:2019hdm, Bemfica2019_conformal1, Bemfica:2020zjp}. In fact, Serantes showed that every admissible realization of its spectral curve has a non-normal non-hydrodynamic relaxation operator \cite{serantes2026rigorousboundstransporthydrodynamic}. Thus, this framework extends beyond conventional kinetic theory to effective descriptions of strongly coupled systems, including holographic models truncated to a finite number of quasinormal-mode poles. Studying non-normal kinetic theories therefore provides a common language for investigating hydrodynamic emergence in both weakly and strongly coupled systems.

To understand the physical consequences of non-normality, we decompose the relaxation operator into its self-adjoint and anti-self-adjoint parts,
\begin{equation}\label{eq:HsHa}
\s=\s_{\mathrm{s}}+\s_{\mathrm{a}}\,, \qquad \qquad \s_{\mathrm{s}}=\dfrac{\s+\s^\dagger}{2}\geq 0\,, \qquad \qquad \s_{\mathrm{a}}=\dfrac{\s-\s^\dagger}{2}=-\s_{\mathrm{a}}^\dagger\,.
\end{equation}
Since $\V$ is self-adjoint, equation \eqref{eq:kinetic} implies the following free-energy balance law
\begin{equation}\label{eq:freeenergybalance}
\partial_t\left(\dfrac{1}{2}\|\Psi\|^2\right)+\partial_x\left(\dfrac{1}{2}(\Psi,\V\Psi)\right)=-(\Psi,\s_{\mathrm{s}}\Psi)\leq 0 \, .
\end{equation}
Hence, $\s_{\mathrm{s}}$ is the dissipative part of the dynamics. The eigenvectors of $\s_{\mathrm{s}}$ define independent dissipation channels, and its eigenvalues determine the rates at which free energy is instantaneously dissipated through these channels. By contrast, $\s_{\mathrm{a}}$ drops out of \eqref{eq:freeenergybalance} and generates a reversible, norm-preserving evolution. A direct calculation gives $[\s,\s^\dagger]=2[\s_{\mathrm{a}},\s_{\mathrm{s}}]$, so that $\s$ is normal if and only if its reversible and dissipative parts commute. Non-normality thus characterizes the dynamical coupling between distinct dissipation channels. If $[\s_{\mathrm{a}},\s_{\mathrm{s}}]=0$, the reversible dynamics maps each eigenspace of $\s_{\mathrm{s}}$ into itself and merely introduces oscillations, so that each dissipation channel relaxes independently, at a rate that can be read off directly from the spectrum. By contrast, if $[\s_{\mathrm{a}},\s_{\mathrm{s}}]\neq 0$, the dissipative and reversible dynamics cannot be simultaneously diagonalized. Physically, this incompatibility can be made precise through the Robertson uncertainty relation \cite{PhysRev.34.163}. Since $\s_{\mathrm{a}}^{\dagger}=-\s_{\mathrm{a}}$, the operator $\mathbb{K}=i\s_{\mathrm{a}}$ is self-adjoint. For any normalized perturbation $\Psi$, we have
\begin{equation}
\Delta_{\Psi}\s_{\mathrm{s}}\,\Delta_{\Psi}\mathbb{K}\geq\frac{1}{2}\left|\left\langle [\s_{\mathrm{s}},\s_{\mathrm{a}}]\right\rangle_{\Psi}\right|,
\label{eq:uncertainty}
\end{equation}
where $\Delta_{\Psi}\mathcal{O}$ denotes the standard deviation of $\mathcal{O}$. Thus, a perturbation generically cannot have simultaneously well-defined instantaneous dissipation and reversible oscillation frequencies. The physical meaning of this incompatibility becomes apparent from the quadratic free energy
$\delta\mathfrak{F}=\|\Psi\|^2/2$ and its instantaneous loss rate under the full homogeneous dynamics, $\mathcal{E}[\Psi]=-d\delta\mathfrak{F}/dt=(\Psi,\s_{\mathrm{s}}\Psi)\geq 0$. Under purely reversible evolution, $\partial_t\Psi=-\s_{\mathrm{a}}\Psi$, one finds
\begin{equation}
\left.\frac{d\delta\mathfrak{F}}{dt}\right|_{\mathrm{rev}}=0,
\qquad
\left.\frac{d\mathcal{E}}{dt}\right|_{\mathrm{rev}}
=-\big(\Psi,[\s_{\mathrm{s}},\s_{\mathrm{a}}]\Psi\big).
\end{equation}
Thus, although reversible dynamics does not dissipate free energy, it can change the rate of dissipation. This admits an operational characterization: two relaxation trajectories $\Psi_{\pm}(t)=e^{-t(\s_{\mathrm{s}}\pm\s_{\mathrm{a}})}\Psi$,
starting from the same perturbation but with opposite reversible
couplings, have identical initial free energies and loss rates, yet their free-energy curvatures differ by $\delta\mathfrak{F}_{+}''(0)-\delta\mathfrak{F}_{-}''(0)
=2\left\langle[\s_{\mathrm{s}},\s_{\mathrm{a}}]
\right\rangle_{\Psi}$. Maximizing its absolute value over normalized perturbations yields $2\|[\s_{\mathrm{s}},\s_{\mathrm{a}}]\|$
for bounded generators. Therefore, non-commutativity quantifies the \emph{reversible control of irreversibility}, which reshapes not only relaxation dynamics but also, as we shall see, hydrodynamic transport.

We are accustomed to extracting dynamical information about a system from the spectrum of its generator. For normal relaxation operators, this strategy is fully justified. Indeed, the spectral theorem implies that $\|(z-\s)^{-1}\|=1/\operatorname{dist}(z,\operatorname{Spectrum}(\s))$, and that every non-hydrodynamic perturbation decays at least as fast as $e^{-t/\tau}$, with $\tau^{-1}$ the relaxation gap. Thus, the spectrum controls both the stationary and the transient response of the system. For non-normal operators, neither statement holds. The resolvent can be arbitrarily large even far from the spectrum, and perturbations can exhibit transient amplification despite a stable spectrum. The dynamics of non-normal systems is governed by the pseudospectrum rather than by the eigenvalues \cite{TrefethenEmbree2005, doi:10.1137/S0036144595295284}. This discrepancy gives rise to a variety of exotic phenomena \cite{doi:10.1126/science.261.5121.578, Schmid2007, PhysRevX.11.031003, PhysRevLett.125.230604, PhysRevLett.127.070402, PhysRevX.11.031019, GanguliHuhSompolinsky2008}. In kinetic theory, the same discrepancy implies that a finite relaxation gap need not control the hydrodynamic gradient expansion, nor bound the magnitude of transport coefficients. As we shall see, even the existence of a finite relaxation gap in every finite-dimensional truncation of a theory does not guarantee that the full theory is gapped.

These considerations raise a natural question: \emph{how does the noncommutativity of dissipative and reversible dynamics (non-normality) fundamentally alter hydrodynamic transport and, together with the current coupling, determine hydrodynamic universality classes?} Our main results are summarized in Section~\ref{sec:summary}. In Sections~\ref{sec:Drude}--\ref{sec:Superfluidity}, we examine three physical examples in detail. The first is a relativistic kinetic theory coupled to dynamical electromagnetic fields. Since the electric field is PT-odd, its coupling to the PT-even kinetic distribution function is antisymmetric, thereby breaking the self-adjointness of $\s$. The second example is neutrino kinetic theory with two-flavor oscillations, where coherent flavor evolution introduces a reversible contribution to $\s$, making it non-Hermitian. The third example is a relativistic Ginzburg--Landau model describing the dynamics of the superfluid order parameter, where the Higgs mode renders the relaxation operator non-self-adjoint. In all three cases, $\s_{\mathrm{a}}$ originates from a reversible coupling that does not commute with collisional relaxation, rendering $\s$ non-normal. Together, these examples illustrate how non-normal relaxation arises naturally in physical systems and provide benchmarks for the spectral structure of such theories. In Sections~\ref{sec:enhancement}--\ref{sec:subdiffusion}, we turn to the general consequences of non-normality for hydrodynamic transport. Since the spectra of non-normal operators do not provide a complete description of their dynamics, we construct kinetic models whose spectra at zero wavenumber resemble those of the relaxation-time approximation (RTA) and of the holographic Christmas tree \cite{PhysRevD.72.086009, Grozdanov_2019}, but whose transport properties differ dramatically from those of their normal counterparts. We also construct infinite-dimensional models in which non-normality changes the transport universality class altogether.

Throughout the article, we adopt the metric signature $(-,+,+,+)$, and work in natural units, $c=\hbar=k_B=1$.

\emph{\textbf{Note Added:}} While this manuscript was being completed, we became aware of an independent and contemporaneous work of Alexandre Serantes \cite{serantes2026rigorousboundstransporthydrodynamic}, with results that are very related to our paper. For a single diffusive mode, both works independently derive the memory kernel and the associated diffusivity, identify $\tau_{0}=\|\mathbb{H}_{\perp}^{-1}\|$ as the timescale controlling the guaranteed convergence of the gradient expansion of the constitutive relation, and establish the same dimension-dependent trace bound on diffusivity, $\mathfrak{D}\leq w^{2}\sum_{n=1}^{N}\gamma_n/|\Omega_n|^{2}$. In particular, our RTA-like model saturates this bound for every $N$, yielding $\mathfrak{D}=Nw^{2}\tau$. For $N=2$, our model is equivalent to the example in Appendix~B.1 of \cite{serantes2026rigorousboundstransporthydrodynamic} at critical damping. Ref.~\cite{serantes2026rigorousboundstransporthydrodynamic} focuses on rigorous bounds on transport coefficients, characterizes when these bounds are saturated, and also derives lower bounds on the convergence radii of hydrodynamic dispersion relations.
However, in contrast to \cite{serantes2026rigorousboundstransporthydrodynamic}, our work investigates how non-normal relaxation dynamics determines hydrodynamic transport, which reveals mechanisms for hidden gaplessness, anomalous transport, and the suppression of diffusion, particularly in infinite-dimensional systems. In fact, we show that, by changing only the coupling of the current to the same gapless relaxation operator, one can obtain diffusion, superdiffusion, or subdiffusion. Our physical examples illustrate how a magnetic diffusion mode can be absorbed into a ballistic continuum, how scattering can enhance neutrino diffusion by suppressing flavor conversion, and how the amplitude and phase of a relativistic condensate mix at finite chemical potential in the presence of a bath. All results in the present work were obtained independently from \cite{serantes2026rigorousboundstransporthydrodynamic}.

\section{Summary of Main Results}
\label{sec:summary}

Our central result is that, for non-normal relaxation operators, the spectrum determines neither the magnitude of transport coefficients, nor the range of validity of the gradient expansion, nor the transport universality class.

Let $e_{0}$ be the normalized conserved mode, satisfying $\mathbb{H}e_{0}$ and $\|e_{0}\|=1$. Since $\mathbb{H}$ is accretive, we also have $\mathbb{H}^{\dagger}e_{0}=0$. Then, we define the orthogonal projectors onto the hydrodynamic and non-hydrodynamic subspaces, as $\mathbb{P}=e_{0}(e_{0},\cdot)$ and $\mathbb{P}_{\perp}=1-\mathbb{P}$.
We consider \eqref{eq:kinetic} with a single conserved density $\rho=(e_0,\Psi)$ and reflection symmetry, so that the linear Euler current vanishes. The non-conserved sector $\Psi_\perp$ relaxes under $\s_\perp$, and couples to density gradients through $\chi=\mathbb{P}_\perp\V e_0$. Eliminating $\Psi_\perp$ exactly, the density Green's function in Fourier-Laplace space is
\begin{equation}\label{eq:summaryGreen}
\widetilde{\rho}(k,\omega)=\dfrac{1}{-i\omega+k^2\,\widetilde{\mathfrak{M}}(k,\omega)}\,, \qquad \qquad \widetilde{\mathfrak{M}}(k,\omega)=\left(\chi,[-i\omega+\s_\perp+ik\V_\perp]^{-1}\chi\right)\,,
\end{equation}
where $\widetilde{\mathfrak{M}}$ is the Laplace transform of the current memory kernel. At $k=0$, the latter is $\mathfrak{M}(t)=(\chi,e^{-\s_\perp t}\chi)$, and it determines the diffusivity and the second moment of density perturbation
\begin{equation}\label{eq:summaryDx2}
\mathfrak{D}=\int_0^\infty \mathfrak{M}(t)\,dt\,, \qquad \qquad \langle x^2(t)\rangle=2\int_0^t (t-u)\,\mathfrak{M}(u)\,du\,.
\end{equation}
Since causality fixes $\mathfrak{M}(0)=\|\chi\|^2\leq w^2$ (with $w=\|\V\|$), transport is controlled by the \emph{temporal structure} of $\mathfrak{M}$. We use four timescales: $\tau$ and $\tau_g$, defined by the smallest real part and the smallest magnitude of the eigenvalues of $\s_\perp$, respectively; $\tau_0=\|\s_\perp^{-1}\|$; and $\Delta_{\mathrm{s}}^{-1}$, with $\Delta_{\mathrm{s}}$ the smallest eigenvalue of $\s_{\mathrm{s}}$. In general, $\Delta_{\mathrm{s}}^{-1}\geq\tau_0\geq\tau_g$. For normal $\s_\perp$, $\Delta_{\mathrm{s}}^{-1}=\tau$ and $\tau_0=\tau_g$, and one recovers the conventional picture \cite{GavassinoLorentzian:2026seq}: $0<\mathfrak{D}\leq w^2\tau$, the gradient expansion converges for $(|\omega|+w|k|)\tau_g<1$, and transport is diffusive whenever the spectrum has a positive relaxation gap.

\emph{1. Enhancement of diffusivity.} For any $N=\dim\mathcal{H}_\perp<\infty$, we prove that
\begin{equation}\label{eq:summarybound}
\mathfrak{D}\leq w^2\operatorname{Re}\operatorname{tr}(\s_\perp^{-1})\leq Nw^2\tau_g\,.
\end{equation}
The bound is optimal: an RTA-like model, whose $\s_\perp$ has the single eigenvalue $\tau^{-1}$ but forms one Jordan block, gives $\mathfrak{D}=Nw^2\tau$, exceeding the normal bound by the number of degrees of freedom coherently coupled to the current. This provides an explicit \emph{counterexample} to the widely used estimate $\mathfrak{D}\lesssim w^2\tau$
\cite{PhysRevLett.119.141601, Baggioli_2021, GavassinoLorentzian:2026seq}, demonstrating that the inverse relaxation gap cannot, in general, be identified with the equilibration timescale governing transport.

Since $\mathfrak{M}(0)$ is fixed, the enhancement is purely temporal. It originates from Jordan tails $\propto t^a e^{-t/\tau}$ or, for diagonalizable operators, from non-orthogonal eigenmodes; for instance, a Christmas-tree spectrum $i\omega_a^\pm=a(1\pm i)/\tau$ gives $\mathfrak{D}\simeq\frac{1}{2}w^2\tau\ln N$. Consequently, there exist kinetic theories for which no causal and stable transient-hydrodynamic description \cite{Denicol_Relaxation_2011,Denicol2012Boltzmann,GavassinoNonHydro2022} with fewer non-hydrodynamic degrees of freedom can reproduce $\mathfrak{D}$ while preserving the gap (Section~\ref{sec:enhancement}).

\emph{2. The pseudospectral gap controls hydrodynamics.} We show that the gradient expansion is guaranteed to converge for $(|\omega|+w|k|)\tau_0<1$, and the sharp bound $\tau_g\leq\tau_0\leq\tau_g\cot(\pi/4N)$ \cite{davies2006} is saturated by the RTA-like model. Hence, at fixed relaxation gap, the guaranteed range of validity of hydrodynamics can shrink as $N^{-1}$. Furthermore, the same timescale controls late times. If $\s_\perp$ is boundedly invertible (equivalently, $\tau_0<\infty$ or $\Delta_{\mathrm{ps}}>0$) and $\|e^{-\s_\perp t}\|\leq B$, we prove the exact identity and bound
\begin{equation}\label{eq:summarynogo}
\langle x^2(t)\rangle=2\mathfrak{D}t-2\left(\chi,\s_\perp^{-2}\left[1-e^{-\s_\perp t}\right]\chi\right)\,, \qquad \qquad \left|\langle x^2(t)\rangle-2\mathfrak{D}t\right|\leq 2(1+B)\|\chi\|^2\tau_0^2\,.
\end{equation}
Thus, for $\Delta_{\mathrm{ps}}>0$, spreading is either diffusive ($\mathfrak{D}>0$) or bounded ($\mathfrak{D}=0$). Consequently, any growing anomalous transport requires the closure of the pseudospectral gap, $\Delta_{\mathrm{ps}}=0$ (Sections~\ref{sec:enhancement} and \ref{sec:superdiffusion}).

\emph{3. Hidden gaplessness.} The RTA-like matrices are the exact truncations, in a Laguerre basis, of $\s_\perp=-\tau^{-1}\partial_y$ on $L^2([0,\infty))$, which transports perturbations along an internal relaxation depth $y$ toward an absorbing boundary at $y=0$ \cite{GavassinoHowAcausalEquaitons:2026fil}. Denoting the spectrum by $\sigma$, we find
\begin{equation}\label{eq:summaryhidden}
\sigma(\s_{\perp,N})=\{\tau^{-1}\}\quad \text{for all } N<\infty\,, \qquad \sigma(\s_{\perp,\infty})=\{\lambda\in\mathbb{C}:\operatorname{Re}\lambda\geq0\}\,, \qquad \|\s_{\perp,N}^{-1}\|=\frac{1}{\Delta_{\mathrm{ps},N}}=\tau\cot\left(\dfrac{\pi}{4N}\right)\,.
\end{equation}
Consequently, the spectral gap remains fixed,
$\Delta_{N}=\tau^{-1}$, whereas the pseudospectral gap
\begin{equation}
\Delta_{\mathrm{ps},N}=\frac{1}{\tau}\tan\left(\frac{\pi}{4N}\right)\sim\frac{\pi}{4N\tau}\longrightarrow 0
\end{equation}
closes as $N\to\infty$. Equivalently, $\tau_{0,N}\sim 4N\tau/\pi\to\infty$. Thus, every finite-dimensional truncation is spectrally gapped, yet its inverse becomes increasingly ill-conditioned as the truncation depth increases. In the infinite-dimensional limit, this gives rise to approximate zero modes that are invisible to every finite-dimensional spectrum. This is impossible for normal operators, for which a uniform gap bounds the resolvent uniformly. Hence, a uniform relaxation gap of the finite truncations does not ensure uniform control over hydrodynamics, and the limits $N\to\infty$ and $t\to\infty$ need not commute (Section~\ref{sec:superdiffusion}).

\emph{4. The current coupling selects the universality class.} Gapless non-hydrodynamic modes \cite{GavassinoGapless:2024rck} are necessary for anomalous transport (Result 2), but not sufficient. Keeping $\s_\perp=-\tau^{-1}\partial_y$ fixed and changing only current coupling $\chi$, we find
\begin{equation}\label{eq:summaryclasses}
\langle x^2(t)\rangle\sim
\begin{cases}
w^2t^2\,, & \text{uniform coupling ($N\to\infty$ limit of the RTA-like model); ballistic transport}\,,\\
t^{3-2p}\,, & \chi\propto(1+y)^{-p}\,, \ \ 1/2<p<1\,; \ \text{superdiffusive transport}\,,\\
t\log^2 t\,, & \chi\propto(1+y)^{-1}\,; \ \text{marginal superdiffusive transport}\,,\\
2\mathfrak{D}t\,, & \chi \text{ decaying faster than } y^{-1}\,, \ \ \int_0^\infty\chi\,dy\neq0\,; \ \text{normal diffusive transport}\,,\\
t^{1-2q}\,, & \int_0^\infty\chi\,dy=0\,, \ \ |\chi|\sim y^{-1-q}\,, \ \ 0<q<1/2\,; \ \text{subdiffusive transport}\,.
\end{cases}
\end{equation}
Superdiffusion arises because $\chi$ weights the arbitrarily slow deep modes too strongly for $\mathfrak{M}(t)\propto t^{1-2p}$ to be integrable. Subdiffusion arises because the current couples with opposite signs to modes with different relaxation times, which produces long-lived anticorrelations, $\mathfrak{M}(t)\propto-t^{-1-2q}$, and $\mathfrak{D}=0$; correspondingly, the diffusivity of the finite truncations vanishes as $\mathfrak{D}_N\propto N^{-2q}$. Thus, $\s_\perp$ determines which relaxation timescales exist, $\chi$ determines which of them transport sees, and the hydrodynamic universality class is set by the infrared structure of $\widetilde{\mathfrak{M}}(k,s)$. Unlike integrability \cite{_nidari__2011, RevModPhys.93.025003, PhysRevLett.122.127202}, nonlinear fluctuations \cite{PhysRevA.16.732, POMEAU197563, Spohn_2014, PhysRevLett.111.230601, PhysRevLett.54.2026}, long-range interactions \cite{PhysRevLett.83.2104, doi:10.1126/science.abk2400, PhysRevB.110.L081403}, or vanishing scattering rates \cite{Wang_2025, PhysRevB.40.10999, SciPostPhys.17.6.150}, here the long-lived modes originate solely from the non-normal structure of the infinite-dimensional limit (Sections~\ref{sec:superdiffusion} and \ref{sec:subdiffusion}).

\emph{5. Suppression of diffusion without relaxation gap closing.} For a normal $\s_\perp$ with a strictly relaxing, gapped spectrum, $\chi\neq0$ implies $\mathfrak{D}>0$. In general, $\mathfrak{D}=(u,\s_{\mathrm{s}}u)$, with $u=\s_\perp^{-1}\chi$ the stationary response to a density gradient, so $\mathfrak{D}=0$ if and only if $\s_{\mathrm{s}}u=0$, which hypocoercivity makes compatible with a gapped spectrum. We construct an isospectral family along which $\mathfrak{D}$ decreases continuously from its normal value to zero. At $\mathfrak{D}=0$, the spreading arrests, $\langle x^2(t)\rangle\to2\|u\|^2$, while streaming couples $u$ to dissipative modes and produces the quartic hydrodynamic mode
\begin{equation}\label{eq:summaryquartic}
\omega(k)=-i\mathfrak{D}_4k^4+\mathcal{O}(k^6)\,, \qquad \qquad \mathfrak{D}_4=\operatorname{Re}\left(\V_\perp u,\s_\perp^{-1}\V_\perp u\right)\geq0\,.
\end{equation}
This is a fracton-like $z=4$ scaling \cite{Gromov_2020} without conventional dipole conservation, which is nevertheless not subdiffusion (Section~\ref{sec:subdiffusion}).

\section{Ultrarelativistic Drude model}
\label{sec:Drude}

Our first physical example of a non-normal kinetic equation is an
electrically conducting medium consisting of stationary positive
ions and an ultrarelativistic degenerate electron gas. The ions
are held at fixed positions and act as a thermal reservoir at
constant temperature $\beta^{-1}$. This system can be regarded
as the relativistic analog of the Drude model.

\subsection{Full nonlinear system}

Let $E^j$ and $B^j$ denote the electric and magnetic fields, and let $f(t,x^j,p^j)$ be the electron distribution function. Neglecting electron spin and bound charges, the equations of motion in Heaviside--Lorentz units are
\begin{equation}\label{DrudeModel}
\begin{split}
&\partial_j E^j =en_p -e \int \dfrac{2d^3 p}{(2\pi)^3} f \, , \\
& \partial_j B^j =0 \, , \\
& \partial_t E^j =(\nabla \times B)^j+e \int \dfrac{2d^3 p}{(2\pi)^3} f v^j \, , \\
& \partial_t B^j =-(\nabla \times E)^j \, , \\
& (\partial_t+v^j \partial_j) f -e [E^j +(v\times B)^j]\dfrac{\partial f}{\partial p^j} = \dfrac{\fFD-f}{\tau} \, .
\end{split}
\end{equation}
The first four lines are Maxwell's equations, with $en_p$ denoting the positive charge density of the stationary ionic background. The last equation is the Boltzmann--Vlasov equation for the electrons in the relaxation-time approximation. The collision term models scattering against the ionic lattice, which randomizes the electron momenta over a characteristic timescale $\tau$. Since the lattice acts as both a momentum sink and a thermal reservoir, these collisions do not conserve the energy or momentum of the electron gas. They do, however, conserve electron number.

To enforce particle-number conservation, the gain term $\fFD=(e^{\beta p^0-\alpha}+1)^{-1}$ is chosen to be the Fermi--Dirac distribution of an electron gas in thermal equilibrium with the stationary ions, at fixed inverse temperature $\beta$, but with the same local particle density as $f$. The parameter $\alpha$ is therefore determined by the matching condition
\begin{equation}\label{Matching}
\int \dfrac{d^3 p}{e^{\beta p^0-\alpha}+1}= \int f\,d^3 p \, .
\end{equation}
Indeed, integrating the Boltzmann--Vlasov equation over momentum, the collision term vanishes by virtue of this matching condition. The Lorentz-force term also integrates to zero, since the force is divergence-free in momentum space, $\partial_{p^j}[E^j+(v\times B)^j]=0$, as follows from the identity $\partial_{p_j}v_k =\partial_{p_j,p_k}^2 p^0 =\partial_{p_k}v_j$. Assuming that the boundary terms vanish, we thus recover the continuity equation as required:
\begin{equation}
\partial_t \int \dfrac{2d^3 p}{(2\pi)^3} f+ \partial_j \int \dfrac{2d^3 p}{(2\pi)^3} f v^j =0 \, .
\end{equation}
Finally, we note that the system \eqref{DrudeModel} is formally identical to its Newtonian counterpart, the only difference being the relation between momentum and velocity. In the ultrarelativistic limit, $p^0=\sqrt{p^j p_j}$ and $v^j=p^j/p^0$, whereas in Newtonian mechanics $v^j=p^j/m$. Indeed, the Lorentz-force law $dp^j/dt=-e[E^j+(v\times B)^j]$ retains the same form in both theories; only the relation between $p^j$ and $v^j$ changes.

\subsection{Linearized transverse sector}

Let us linearize \eqref{DrudeModel}-\eqref{Matching} around a global equilibrium state with vanishing electromagnetic fields and no net charge density. Assuming that the gradients point in direction $x$, we obtain
\begin{equation}\label{DrudeLinear}
\begin{split}
&\partial_x E^x = -e \int \dfrac{2d^3 p}{(2\pi)^3} \delta f \, , \\
& \partial_x B^x =0 \, , \\
& \partial_t E^x =e \int \dfrac{2d^3 p}{(2\pi)^3} \delta f v^x \, , \\
& \partial_t E^y =-\partial_x B^z+e \int \dfrac{2d^3 p}{(2\pi)^3} \delta f v^y \, , \\
& \partial_t E^z =\partial_x B^y+e \int \dfrac{2d^3 p}{(2\pi)^3} \delta f v^z \, , \\
& \partial_t B^x =0 \, , \\
& \partial_t B^y =\partial_x E^z \, , \\
& \partial_t B^z =-\partial_x E^y \, , \\
& (\partial_t+v^x \partial_x) \delta f  = \tau^{-1} \dfrac{\fFD(1{-}\fFD)\int \delta f d^3 p}{\int \fFD (1{-}\fFD) d^3 p}-\tau^{-1}\delta f -e E^j v_j \fFD(1{-}\fFD)\beta \, ,
\end{split}
\end{equation}
where $\fFD$ is evaluated on the background state, whose chemical potential is fixed by charge neutrality. We have already used the matching condition \eqref{Matching} to eliminate $\delta\alpha$.

Since the equilibrium state is isotropic, the linearized
equations decompose into independent sectors, which transform differently under rotations
around the $x$--axis. The only sector containing
nontrivial hydrodynamic (i.e. gapless) excitations is the
transverse spin-1 channel, since in the longitudinal spin-0
channel Gauss' law replaces ordinary charge diffusion with
plasma oscillations. We therefore focus on the transverse
sector and, without loss of generality, retain only the
electromagnetic components $E^y$ and $B^z$. For the
distribution function, we adopt the transverse ansatz
\begin{equation}
\delta f=\dfrac{2}{\sqrt{\chi}}\fFD(1{-}\fFD)\beta\dfrac{v^y}{\sqrt{1-v_x^2}} \psi(t,x,v_x) \, , \qquad \qquad\qquad \text{with } \chi=\left(\dfrac{\partial n_e}{\partial \mu_e} \right)_T= \int \dfrac{2d^3 p}{(2\pi)^3} \fFD (1-\fFD)\beta \, .
\end{equation}
The normalization of $\psi$ is chosen so that the quadratic free-energy density takes the simple form
\begin{equation}
2\Delta\mathfrak{F}=E_y^2 +B_z^2 +\int \dfrac{2d^3 p}{(2\pi)^3} \dfrac{(\delta f)^2}{\fFD (1-\fFD)\beta}=E_y^2 +B_z^2 +\int_{-1}^1  \psi^2 dv_x \, .
\end{equation}
This identifies $\Psi=[E_y,B_z,\psi]^T$ as the Onsager-normalized state vector, which lives in $\mathcal{H}=\mathbb{C}^2\oplus L^2([-1,1])$, naturally endowed with the Onsager inner product $(\Phi,\Psi)=E_y^{\Phi*}E_y^\Psi+B_z^{\Phi*}B_z^\Psi+(\phi,\psi)$, where $( \phi,\psi)=\int_{-1}^{1} \phi^*\psi dv_x$. The system \eqref{DrudeLinear} then becomes
\begin{equation}\label{DrudeTranversal}
\begin{split}
& \partial_t E_y +\partial_x B_z= \dfrac{\sqrt{e^2\chi}}{2} (\sqrt{1-v_x^2},\psi) \, , \\
& \partial_t B_z +\partial_x E_y=0 \, , \\
& (\partial_t+v^x \partial_x) \psi  = -\tau^{-1} \psi -  \dfrac{\sqrt{e^2\chi}}{2} \sqrt{1-v_x^2} \, E_y \, ,
\end{split}
\end{equation}
where the coupling between $E_y$ and $\psi$ is antisymmetric, as required by the Onsager--Casimir relations for variables of opposite PT parity. Indeed, comparing \eqref{DrudeTranversal} with \eqref{eq:kinetic}, and introducing the unit vector $e_0=\sqrt{1{-}v_x^2}/\|\sqrt{1{-}v_x^2}\|$ and the plasma frequency $\omega_p =\sqrt{e^2 \chi/3}$, the relevant operators turn out to be
\begin{equation}
\V=\begin{bmatrix}
0 & 1 & 0 \\
1 & 0 & 0 \\
0 & 0 & v^x \\
\end{bmatrix}\, , \qquad \qquad \qquad
\s=\begin{bmatrix}
0 & 0 & -\omega_p ( e_0, \cdot ) \\
0 & 0 & 0 \\
\omega_p e_0 & 0 & \tau^{-1} \\
\end{bmatrix} \, .
\end{equation}

\subsection{Excitation spectrum at zero wavenumber}

Under a spacetime dependence of the form
$\Psi\propto e^{ikx-i\omega t}$, equation \eqref{eq:kinetic}
reduces to $(\s+ik\V)\Psi=i\omega\Psi$. Hence, at $k=0$,
the quasinormal frequencies of the system are given by
$i\omega\in\operatorname{Spectrum}(\s)$. The eigenvalues
and eigenvectors of $\s$ can be determined explicitly:
\begin{equation}\label{diagonalizesigma}
\s \begin{bmatrix}
0 \\
1 \\
0
\end{bmatrix}=0,
\qquad
\s \begin{bmatrix}
0 \\
0 \\
e_0^\perp
\end{bmatrix}
=\tau^{-1}
\begin{bmatrix}
0 \\
0 \\
e_0^\perp
\end{bmatrix},
\qquad
\s \begin{bmatrix}
-1{\pm}\sqrt{1{-}(2\omega_p\tau)^2} \\
0 \\
2\omega_p\tau e_0
\end{bmatrix}
=
\frac{1{\pm}\sqrt{1{-}(2\omega_p\tau)^2}}{2\tau}
\begin{bmatrix}
-1{\pm}\sqrt{1{-}(2\omega_p\tau)^2} \\
0 \\
2\omega_p\tau e_0
\end{bmatrix}.
\end{equation}
The first eigenvector corresponds to the only conserved degree of freedom, namely a uniform magnetic field. At finite wavenumber, this gives rise to the hydrodynamic mode associated with magnetic diffusion.
The second eigenspace describes the usual RTA relaxation
sector and has infinite multiplicity, since every function
orthogonal to $e_0$ belongs to it. These modes carry no
electric current (which is proportional to
$(e_0,\psi)$) and therefore decouple from
the electric field. The remaining two modes describe
the coupled dynamics of the electric field and the current.
For $\omega_p\tau>1/2$, their frequencies acquire nonzero
real parts, corresponding to damped plasma oscillations.
In the limit $\omega_p\tau\gg1$, the oscillation frequency
approaches $\omega_p$. At the critical value
$\omega_p\tau=1/2$, the two eigenvalues coincide and
$\s$ develops a nontrivial Jordan block.

\subsection{Excitation spectrum at finite wavenumber}

At finite $k$, the quasinormal frequencies satisfy $i\omega\in\operatorname{Spectrum}(\s+ik\V)$. The operator $\s+ik\V$ differs by a finite-rank perturbation from the direct sum of a two-dimensional electromagnetic operator and the multiplication operator $\tau^{-1}+ikv^x$. Hence, its essential spectrum coincides with the usual RTA ballistic continuum
\begin{equation}
i\omega=\tau^{-1}+[-ik,ik] \, .  
\end{equation}
The discrete eigenvalues outside this continuum can be determined by solving
\begin{equation}
\begin{split}
&-i\omega E_y +ikB_z=\omega_p ( e_0,\psi) \, , \\
&-i\omega B_z +ik E_y =0 \, , \\
& \psi =-\dfrac{\omega_p\tau  E_y e_0}{1-i\omega\tau+ik\tau v^x} \, ,\\
\end{split}
\end{equation}
where the denominator must remain nonzero for all $v^x\in[-1,1]$. Eliminating the electromagnetic fields and the distribution function yields the determinantal condition
\begin{equation}\label{parametricplasma}
\begin{split}
&r^2 (1-i\omega\tau)^3+(1-i\omega\tau)(i\omega\tau)^2 +  \dfrac{3}{2} (\omega_p \tau)^2  \left[\dfrac{1}{r^2}-\left(1+\dfrac{1}{r^2} \right)\dfrac{\arctan(r)}{r} \right] i\omega \tau =0 \, , \\
& k\tau=(1-i\omega\tau) r \, . \\
\end{split}
\end{equation}
These equations provide a parametric representation of the discrete spectrum. Indeed, the first equation is cubic in $i\omega\tau$ and can therefore be solved for $\omega$ as a function of $r$. Substitution into the second equation then determines $k(r)$. The three resulting branches are continuations of the magnetic diffusion mode and the two plasma modes identified at zero wavenumber, as long as they remain isolated from the ballistic continuum.
The diffusive mode admits the small-wavenumber expansion $i\omega=\mathfrak{D}_M k^2+\mathcal{O}(k^4)$, with magnetic diffusivity\footnote{This simple model already violates the spectral-gap bound on diffusion derived for self-adjoint kinetic theories \cite{GavassinoLorentzian:2026seq}. Indeed, when $\omega_p\tau=1/2$, the relaxation gap is $(2\tau)^{-1}$, so the bound would require $\mathfrak{D}_M\leq 2\tau$. Instead, we find $\mathfrak{D}_M=4\tau$.}
\begin{equation}
\mathfrak{D}_M=(\omega_p^2\tau)^{-1}\,.
\end{equation}

\begin{figure}[h!]
    \centering
\includegraphics[width=0.45\linewidth]{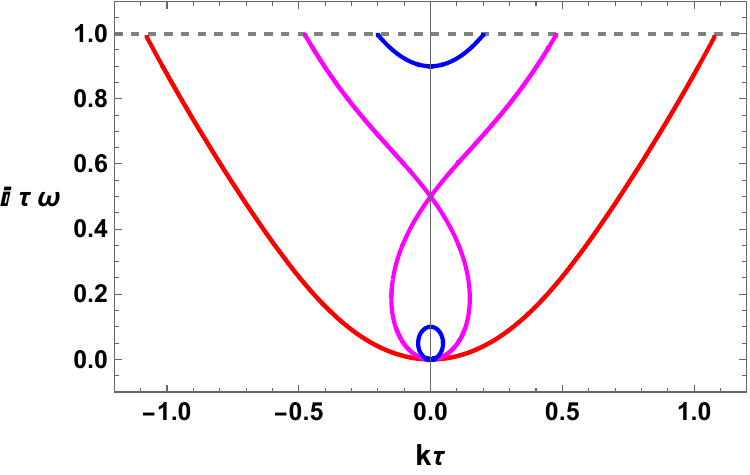}\hspace{0.5cm}
\includegraphics[width=0.47\linewidth]{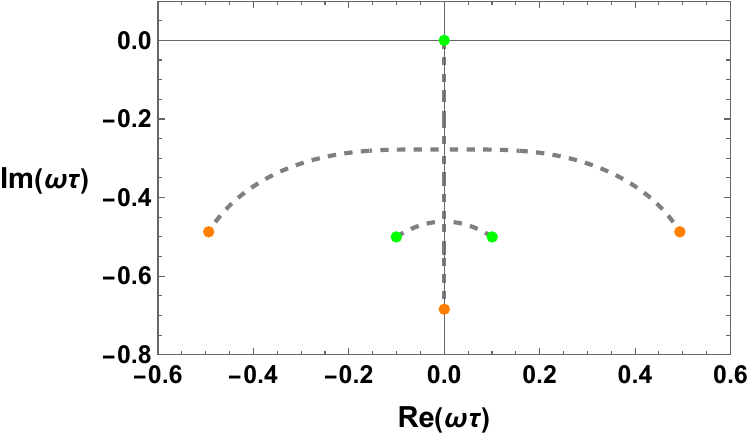}
\caption{Excitation spectrum of the ultrarelativistic Drude model. \textit{Left panel}: Non-propagating Fourier modes ($k,i\omega\in\mathbb R$) for $\omega_p\tau=0.3$ (blue), $0.5$ (magenta), and $1$ (red). For $(\omega_p\tau)^2\ll1$, magnetic diffusion is approximately governed by the telegrapher equation $\partial_t B_z\approx\mathfrak D_M(\partial_x^2-\partial_t^2)B_z$. The hydrodynamic mode collides with the slow plasma mode and becomes propagating, while the fast plasma mode is absorbed into the ballistic cut. This behavior persists up to $\omega_p\tau=0.5$, beyond which the plasma modes acquire nonzero real frequencies already at $k=0$. In the narrow interval $0.5<\omega_p\tau\lesssim0.55$, the plasma modes initially oscillate, then collide and become overdamped. One is subsequently absorbed into the ballistic cut, while the other collides with the hydrodynamic mode, producing a propagating pair (right panel). For $\omega_p\tau\gtrsim0.55$, the plasma modes remain propagating, and the magnetic diffusion mode is absorbed directly into the cut. \textit{Right panel}: Mode trajectories for real $r\in[0,0.7]$ at $\omega_p\tau=0.51$, with green and orange points marking $r=0$ and $r=0.7$, respectively. The wavenumber $k$ is real only at $r=0$, or when the frequency lies on the imaginary axis. At the outer orange points, $k\tau\approx0.36\pm0.35i$.}
    \label{fig:PlasmaOsc}
\end{figure}

We remark that, in Eq. \eqref{parametricplasma}, the parameter $r=k\tau/(1{-}i\omega\tau)$ is generally complex. A complete reconstruction of the spectrum for arbitrary $k\in\mathbb C$ would therefore require exploring all three branches over the complex $r$-plane, resulting in a representation that is difficult to visualize. However, for non-propagating Fourier modes ($k\,{\in}\,\mathbb R$ and $i\omega\,{\in}\,\mathbb R$), $r$ is real, and \eqref{parametricplasma} reduces to ordinary parametric curves in the $(i\omega\tau,k\tau)$ plane (see figure \ref{fig:PlasmaOsc}, left panel).

The restriction to real $r$ also provides information about propagating modes. Consider two modes with nonzero $\mathrm{Re}(\omega)$ that collide on the imaginary-frequency axis as $k$ varies. At the collision, both $k$ and $i\omega$ are real, and hence $r$ is real. Thus, the real-$r$ parametrization determines the exact location of the collision at real wavenumber. Before the collision, the same parametrization generally yields complex values of $k$, whose imaginary parts vanish as the collision is approached. The resulting curves therefore approximate the trajectories of the propagating Fourier modes near the collision (see figure \ref{fig:PlasmaOsc}, right panel).

\section{Neutrino Kinetic Theory with Two-Flavor Oscillations}
\label{sec:Neutrino}

Our second example of a non-normal kinetic equation is provided by neutrino quantum kinetics \cite{Vlasenko:2013fja,Richers:2019grc}. Specifically, we consider a gas of neutrinos oscillating between two flavors (electron and muon) as they propagate through an electron-rich medium that induces elastic, isotropic scattering of electron neutrinos.

\subsection{Neutrino Boltzmann equation}

In quantum kinetics, the distribution function $f(t,x^j,p^j)$ takes the form of a flavor density matrix, whose diagonal entries are the ordinary phase-space distributions of each flavor, while the off-diagonal entries describe quantum coherences. In a two-flavor $\{e,\mu\}$ system, we can write
\begin{equation}
f=
\begin{bmatrix}
f^e & f^x+if^y \\
f^x-if^y & f^\mu
\end{bmatrix}  \qquad \qquad (\text{with }f^e,f^\mu,f^x,f^y \in \mathbb{R}) \, .
\end{equation}
The quantum Boltzmann equation takes the form $(\partial_t+v^j\partial_j)f=-i[H,f]+C$,
where $v^j=p^j/p$ is the neutrino velocity in the ultrarelativistic limit, $H$ is the flavor-oscillation Hamiltonian, and $C$ is the collision integral. Here, we consider the following simplified model:
\begin{equation}
H=\dfrac{\omega_0}{2}
\begin{bmatrix}
0&1\\
1&0
\end{bmatrix}
\, , \qquad\qquad
C=\dfrac{1}{\tau}
\begin{bmatrix}
\langle f^e\rangle-f^e &
-\dfrac{f^x+if^y}{2}\\[1mm]
-\dfrac{f^x-if^y}{2}&0
\end{bmatrix} \, .
\end{equation}
Despite its simplicity, this model retains the essential interplay between coherent flavor oscillations and flavor-dependent scattering. The Hamiltonian generates coherent flavor mixing, while the collision operator describes elastic, isotropic scattering against the background medium. Only electron neutrinos scatter, at rate $\tau^{-1}$, whereas muon neutrinos are taken to be noninteracting. This is an idealization: in the Standard Model, both flavors scatter on electrons through neutral-current interactions, while electron neutrinos also have a charged-current contribution.

The diagonal electron-neutrino collision term is the usual isotropic elastic-scattering kernel, where
\begin{equation}
\langle f^e\rangle(t,\mathbf{x},p)
=\int\frac{d^2\Omega_{\mathbf{v}}}{4\pi}
f^e(t,\mathbf{x},p\mathbf{v})
\end{equation}
denotes the angular average at fixed momentum magnitude $p$. Thus, scattering isotropizes the electron-neutrino distribution without changing its energy distribution. The diagonal muon-neutrino collision term vanishes identically, so that muons can relax only through flavor oscillations coupled to electron-neutrino scattering.
Scattering also destroys flavor coherence. In the present model, the off-diagonal components relax at the rate $(2\tau)^{-1}$, corresponding to half the electron-neutrino scattering rate. This follows from the anticommutator structure of the collision loss term when the scattering amplitude of the muon flavor is set to zero \cite{Richers:2019grc}.

Elastic scattering and coherent flavor oscillations conserve the total neutrino current. In particular, we have
\begin{equation}
\partial_\mu \int \dfrac{d^3 p}{(2\pi)^3} 
\begin{bmatrix}
1 \\
\mathbf{v}
\end{bmatrix}^\mu \operatorname{Tr} f =
\int \dfrac{d^3 p}{(2\pi)^3}  \operatorname{Tr} \left(-i[H,f]+C \right)= 
\int \dfrac{d^3 p}{(2\pi)^3}   \dfrac{\langle f^e \rangle -f^e}{\tau}=0 \, ,
\end{equation}
where we used the fact that the trace of a commutator vanishes and that angular averaging preserves the momentum integral. In fact, since scattering is elastic and the Hamiltonian does not couple different momentum magnitudes, neutrino number is conserved separately at each fixed $p$.

\subsection{Linearized longitudinal sector}

The equilibrium state of neutrino kinetics is $f=\fFD\times \text{Identity}$, where $\fFD=(e^{\beta p-\alpha}+1)^{-1}$ is the Fermi-Dirac distribution at the inverse temperature $\beta$ and fugacity $\alpha$ imposed by the environment. In particular, all flavors have the same occupation numbers in equilibrium, and the coherences vanish\footnote{Strictly speaking, the equilibrium distribution function should be $f=(e^{\beta(p+H)-\alpha}+1)^{-1}$. However, at the order considered in neutrino quantum kinetics, $\beta\omega_0\ll1$, so the contribution of $H$ to the equilibrium energy is neglected, while its effect on flavor oscillations is retained. This approximation is also reflected in the streaming term $v^j\partial_j$, which treats neutrinos as effectively massless.}. Perturbing the Boltzmann equation around this state, and assuming that all gradients point in the $x$ direction, we obtain
\begin{equation}\label{neutrinoosci}
\begin{split}
(\partial_t +v^x \partial_x)\delta f^e={}&  \tau^{-1}(\langle \delta f^e \rangle -\delta f^e)-\omega_0 \delta f^y\, , \\
(\partial_t +v^x \partial_x)\delta f^\mu={}& \omega_0 \delta f^y \, , \\
(\partial_t +v^x \partial_x)\delta f^x={}& -(2\tau)^{-1}\delta f^x \, , \\
(\partial_t +v^x \partial_x)\delta f^y={}& -(2\tau)^{-1}\delta f^y+\frac{\omega_0}{2}(\delta f^e -\delta f^\mu) \, . \\
\end{split}
\end{equation}
Moreover, using information-current techniques \cite{GavassinoGibbs2021,GavassinoCausality2021,RochaGavassinoFlucut:2024afv}, one finds that the quadratic free-energy density is
\begin{equation} 
2\Delta\mathfrak{F}= \int \dfrac{d^3 p}{(2\pi)^3}  \dfrac{\operatorname{Tr}[(\delta f)^2]}{\fFD(1{-}\fFD)\beta} = \int \dfrac{d^3 p}{(2\pi)^3}  \dfrac{(\delta f^e)^2 {+}(\delta f^\mu)^2 {+}2(\delta f^x)^2{+}2(\delta f^y)^2}{\fFD(1{-}\fFD)\beta} \, .
\end{equation}
Since the evolution operator is independent of the momentum magnitude, the spectral problem is identical at every fixed $p$. We may therefore restrict the radial dependence of the perturbations to the thermal profile $f_{\rm FD}(1-f_{\rm FD})$ at the background temperature $\beta^{-1}$, without loss of spectral information. Furthermore, the hydrodynamic excitations belong to the longitudinal (spin-0) sector, where particle diffusion takes place. We thus restrict attention to perturbations that are isotropic under rotations around the $x$ axis. Finally, equation \eqref{neutrinoosci} shows that $\delta f^x$ evolves independently of the other variables, forming a purely relaxational kinetic sector with damping rate $(2\tau)^{-1}$ at all wavenumbers. Since it does not couple to the conserved quantities, we may consistently set it to zero. This leads us to the ansatz:
\begin{equation}
\delta f=\sqrt{\dfrac{2}{\chi}}\fFD (1{-}\fFD)\beta\begin{bmatrix}
\psi^e & i\psi^y/\sqrt{2}\\
-i\psi^y/\sqrt{2} & \psi^\mu \\
\end{bmatrix} \qquad\qquad \text{with } \chi =\left(\dfrac{\partial n_{\nu_e}}{\partial \mu} \right)_T=\int \dfrac{d^3 p}{(2\pi)^3}  \fFD (1{-}\fFD)\beta \, ,
\end{equation}
where $\psi^I=\psi^I(t,x,v_x)$. The resulting degree of freedom $\Psi=[\psi^e,\psi^\mu,\psi^y]^T$ is Onsager-normalized, its free-energy density being $2\Delta\mathfrak{F}= \int_{-1}^{1}  [(\psi^e)^2 {+}(\psi^\mu)^2{+}(\psi^y)^2] dv_x$. Hence, we have $\mathcal{H}=L^2([-1,1])\oplus L^2([-1,1])\oplus L^2([-1,1])$, with Onsager inner product $(\Phi,\Psi)=(\phi^e,\psi^e)+(\phi^\mu,\psi^\mu)+(\phi^y,\psi^y)$, where again $(\phi^I,\psi^I)=\int_{-1}^1 (\phi^I)^*\psi^I dv_x$. The system \eqref{neutrinoosci} then becomes
\begin{equation}\label{rememberthecoehrence}
\begin{split}
(\partial_t +v^x \partial_x)\psi^e={}&  \tau^{-1}\left[\dfrac{(1,\psi^e)}{2} -\psi^e\right]-\dfrac{\omega_0}{\sqrt{2}} \psi^y\, , \\
(\partial_t +v^x \partial_x)\psi^\mu={}& \dfrac{\omega_0}{\sqrt{2}} \psi^y \, , \\
(\partial_t +v^x \partial_x)\psi^y={}& -(2\tau)^{-1}\psi^y+\frac{\omega_0}{\sqrt{2}}(\psi^e -\psi^\mu) \, , \\
\end{split}
\end{equation}
which has the form \eqref{eq:kinetic}. In particular, introducing the unit vector $e_0=1/\|1\|$ and the dimensionless number $\Omega=\omega_0\tau/\sqrt{2}$, the relevant operators are found to be
\begin{equation}\label{VandSigmainneutrinos}
\V=\begin{bmatrix}
v^x & 0 & 0 \\
0 & v^x & 0 \\
0 & 0 & v^x \\
\end{bmatrix}\, , \qquad \qquad \s =\dfrac{1}{\tau}\begin{bmatrix}
1{-}e_0(e_0,\cdot) & 0 & \Omega \\
0 & 0 & -\Omega \\
-\Omega & \Omega & 1/2 \\
\end{bmatrix} \, .
\end{equation}
We see that the coupling between $\psi^y$ and the flavor populations is antisymmetric, making $\s$ non-self-adjoint whenever $\omega_0\neq0$. This is consistent with Onsager--Casimir reciprocity. Indeed, the Hamiltonian is invariant under the PT transformation $f(t,x,p^j)\to f^*(-t,-x,p^j)$, under which $\psi^e$ and $\psi^\mu$ are even, while $\psi^y$ is odd. The antisymmetric couplings therefore connect variables of opposite PT parity, as required.

\subsection{Excitation spectrum at zero wavenumber}

Despite the apparent simplicity of the model, the excitation spectrum is rather rich. At $k=0$, we need to solve the eigenvalue equation $\s\Psi=i\omega\Psi$, which yields six generically distinct eigenfrequencies. Three of them have multiplicity one and are obtained by setting $\psi^I\propto e_0$. Their values are
\begin{equation}
i\omega_1=0 \, , \qquad\qquad\qquad
i\omega_{2,3}=\dfrac{1}{4\tau}\pm\sqrt{\dfrac{1}{16\tau^2}-\omega_0^2} \, .
\end{equation}
The first mode corresponds to an equilibrium state obtained by globally shifting the chemical potential. At finite $k$, it gives rise to the hydrodynamic mode associated with particle diffusion. The other two modes describe flavor equilibration in a neutrino population that is already isotropic in momentum space. Physically, these modes are the neutrino analog of ordinary chemical relaxation, and become oscillatory when $\omega_0\tau>1/4$.

The remaining three modes have infinite multiplicity and are obtained by setting $\psi^I\in e_0^\perp$. Their frequencies are
\begin{equation}\label{iomega456}
i\omega_4=\dfrac{1}{2\tau} \, , \qquad\qquad\qquad
i\omega_{5,6}=\dfrac{1}{2\tau}\pm\sqrt{\dfrac{1}{4\tau^2}-\omega_0^2} \, .
\end{equation}
These modes describe the relaxation and flavor oscillations of coherent neutrino beams. The first decays at the fixed rate $(2\tau)^{-1}$, while the other two become oscillatory when $\omega_0\tau>1/2$.

\subsection{Excitation spectrum at finite wavenumber}

\begin{figure}[h!]
    \centering
\includegraphics[width=0.45\linewidth]{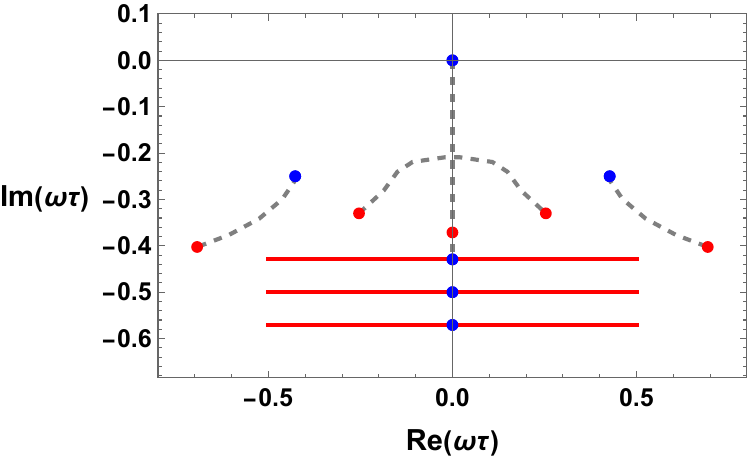}\hspace{0.5cm}
\includegraphics[width=0.45\linewidth]{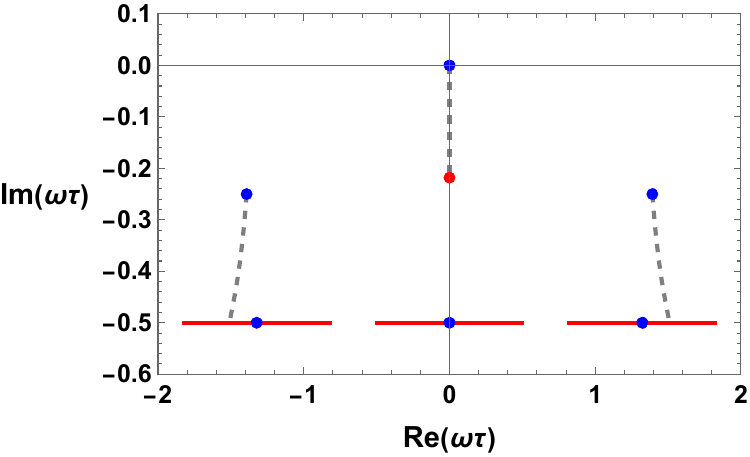}
\caption{Excitation spectrum of two-flavor neutrino kinetic theory at $k\tau=0$ (blue) and $k\tau=0.5$ (red), for $\Omega=0.35$ (left) and $\Omega=1$ (right). The gray dashed curves trace the trajectories of the discrete modes as $k\tau$ varies from $0$ to $0.5$. \textit{Left panel:} Since $1/(4\sqrt{2})<\Omega<1/(2\sqrt{2})$, the ballistic modes are overdamped, whereas the isotropic flavor-equilibration modes are oscillatory. As $k$ increases, the ballistic excitations broaden into RTA-like branch cuts. The diffusive mode moves downward and eventually collides with another purely damped mode emerging from the uppermost cut. Beyond the collision, the two modes form a propagating pair. An additional purely damped mode emerges from the cut at $k\tau\approx0.47$. \textit{Right panel:} For $\Omega>1/(2\sqrt{2})$, two of the ballistic modes are oscillatory. As $k$ increases, the ballistic eigenvalues broaden into branch cuts, while the discrete modes move toward larger damping rates. The diffusive mode is eventually absorbed into the cut emanating from $i\omega_4$, while the discrete flavor-equilibration modes are absorbed into the cuts emanating from $i\omega_{5,6}$.}
\label{fig:NeutrinoOsc}
\end{figure}

At finite $k$, the quasinormal frequencies satisfy $i\omega\in\operatorname{Spectrum}(\s+ik\V)$. In equation \eqref{VandSigmainneutrinos}, we immediately see that the term $\propto e_0(e_0,\cdot)$ has rank $1$. Hence, we can drop it in the calculation of the essential spectrum, which is then determined by the condition
\begin{equation}
\det \begin{bmatrix}
1{-}i\omega\tau{+}ik\tau v^x & 0 & \Omega \\
0 & {-}i\omega\tau{+}ik\tau v^x  & -\Omega \\
-\Omega & \Omega & 1/2{-}i\omega\tau{+}ik\tau v^x \\
\end{bmatrix}=0\qquad\qquad\qquad \text{for }v_x \in [-1,1] \, .
\end{equation}
This gives three ballistic branch cuts, located at
\begin{equation}
i\omega=i\omega_{4,5,6}+[-ik,ik] \, .
\end{equation}
The remaining discrete modes are obtained by solving
$(\s +ik\V-i\omega)\Psi=0$ under the constraint that $i\omega$ does not belong to the essential spectrum. Explicitly, this gives the condition
\begin{equation}
\underbrace{\begin{bmatrix}
1{-}i\omega\tau{+}ik\tau v^x & 0 & \Omega \\
0 & {-}i\omega\tau{+}ik\tau v^x  & -\Omega \\
-\Omega & \Omega & 1/2{-}i\omega\tau{+}ik\tau v^x \\
\end{bmatrix}}_{M}\begin{bmatrix}
\psi^e \\
\psi^\mu \\
\psi^y \\
\end{bmatrix}=\begin{bmatrix}
e_0(e_0,\psi^e)\\
0 \\
0 \\
\end{bmatrix} \, ,
\end{equation}
where the matrix $M$ is invertible for all $v_x\in [-1,1]$. Multiplying both sides by $M^{-1}$, and taking the inner product with $[e_0,0,0]^T$, we obtain the condition
\begin{equation}\label{Mee}
\int_{-1}^1
\left[M_{ee}^{-1}(i\omega,ik,v_x)-1\right]dv_x=0 \, .
\end{equation}
This determines the discrete dispersion relations $\omega(k)$ as implicit functions, which can be evaluated numerically. We find three such dispersion relations emanating from $i\omega_{1,2,3}$, plus possibly some additional modes emerging from the cuts at specific values of $k$. In figure \ref{fig:NeutrinoOsc}, we provide two examples.

The hydrodynamic mode describes the diffusion of the total density of neutrinos as they propagate through the medium. Expanding \eqref{Mee} for small $\omega$ and $k$, we can write $i\omega=\mathfrak{D}_N k^2+\mathcal{O}(k^4)$, with neutrino diffusivity
\begin{equation}
\mathfrak{D}_N=\frac{2 \tau}{3} +\frac{1}{6 \omega_0^2\tau} \, .
\end{equation}
This formula has a simple physical interpretation. When $\omega_0\tau\gg1$, neutrinos undergo many flavor oscillations over a timescale $\tau$, so they effectively experience a flavor-averaged interaction. The diffusivity is therefore $2\tau/3$, corresponding to a random walk at speed $1$ and with mean free path $2\tau$. By contrast, when $\omega_0\tau\ll1$, flavor mixing is very slow, and muon neutrinos effectively decouple, leading to a divergence of the diffusivity. One might intuitively expect that, since neutrinos oscillate on a timescale $\omega_0^{-1}$ and muon neutrinos can scatter only after converting into electron neutrinos, their mean free time should be of order $\omega_0^{-1}$. This would suggest a diffusivity $\mathfrak{D}_N\approx(6\omega_0)^{-1}$, where the factor $1/3$ comes from the angular average and the factor $1/2$ from the equal equilibrium populations of the two flavors. However, this intuition neglects the quantum Zeno effect: scattering acts as a flavor measurement, destroying the coherence $\psi^y$ over a timescale $2\tau$ (see equation \eqref{rememberthecoehrence}) and suppressing flavor conversion by a factor $\omega_0\tau$. Indeed, equation \eqref{iomega456} shows that, for $\omega_0\tau\ll1$, the longest-lived coherent neutrino beam, consisting predominantly of muon neutrinos, has a relaxation time $(i\omega_6)^{-1}\approx(\omega_0^2\tau)^{-1}$. This yields the correct limiting diffusivity $\mathfrak{D}_N\approx(6\omega_0^2\tau)^{-1}$.

\section{Relativistic Ginzburg--Landau Model of Superfluidity}
\label{sec:Superfluidity}

Our third example of a non-normal kinetic-like model is the order-parameter dynamics of a $U(1)$ superfluid. In fact, while the usual two-fluid model of superfluidity admits a reformulation of the form \eqref{eq:kinetic} with $\s$ self-adjoint \cite{GavassinoUniveraalityI2023odx,GavassinoUniversalityII:2023qwl} (both the normal and superfluid degrees of freedom are densities and velocities, which are PT-even), the Ginzburg-Landau extension that includes fluctuations in the magnitude of the condensate introduces a massive Higgs mode, which is naturally oscillatory. Its reversible dynamics requires a pair of conjugate degrees of freedom with opposite PT parity, giving rise to antisymmetric couplings that break the self-adjointness of $\s$. The resulting model is the subject of this section.

\subsection{Dissipative Ginzburg--Landau equation}

Let $\varphi(x^\mu)$ be the complex order parameter of a superfluid, with Lagrangian density
\begin{equation}\label{lagrangian}
\mathcal{L}=-\dfrac{1}{2} \partial_\mu \varphi^* \partial^\mu \varphi -\dfrac{g}{4} (|\varphi|^2-v)^2 \, .
\end{equation}
The potential has the usual Mexican-hat form, with $g\,{>}\,0$ the quartic coupling and $v\,{>}\,0$ the squared vacuum magnitude of $\varphi$. If the system is in contact with a heat bath at constant temperature $T$ and chemical potential $\mu$, and the normal component is maintained in equilibrium with the bath, the relevant thermodynamic free-energy density is $\mathfrak{F}=T^{00}-\mu J^0$, where $T^{\mu\nu}$ and $J^\mu$ are the Noether stress-energy tensor and particle current associated with \eqref{lagrangian}. This gives
\begin{equation}\label{kleingordonfreenerggy}
\mathfrak{F}=\frac{1}{2}\left[(\partial_t \varphi^* {-}i\mu \varphi^*) (\partial_t \varphi{+}i\mu \varphi)  +\partial_j \varphi^* \partial^j \varphi\right]+\dfrac{g}{4}|\varphi|^4-\dfrac{1}{2} (gv+\mu^2)|\varphi|^2 +\dfrac{g}{4}v^2 \, .
\end{equation}
The scalar field should obey the Euler--Lagrange equation derived from \eqref{lagrangian}, supplemented by a dissipative coupling to the environment that decreases the total free energy. The simplest such model is
\begin{equation}\label{kleingordondissipative}
\partial_\mu \partial^\mu \varphi -g(|\varphi|^2 -v)\varphi=\tau^{-1}(\partial_t +i\mu)\varphi \, ,
\end{equation}
where $\tau$ is a relaxation timescale. Under this dynamics, the free energy decreases according to
\begin{equation}
\dfrac{d}{dt}\int \mathfrak{F} d^3 x = -\frac{1}{\tau}\int (\partial_t \varphi^* {-}i\mu \varphi^*) (\partial_t \varphi{+}i\mu \varphi)  \, d^3 x \leq 0 \, .
\end{equation}
The homogeneous equilibrium configuration minimizing the free energy is $\varphi=e^{-i\mu t}\varphi_0$, with $\varphi_0=\sqrt{v+\mu^2/g}$. The factor $e^{-i\mu t}$ implements the Josephson relation, according to which the phase of the superfluid order parameter evolves at a rate set by the chemical potential. The amplitude $\varphi_0$ minimizes the effective grand-canonical potential, whose Mexican-hat minimum is shifted by the chemical potential.

\subsection{Linearized dynamics}

We now expand \eqref{kleingordonfreenerggy} and \eqref{kleingordondissipative} around global equilibrium. In particular, we set $\varphi=e^{-i\mu t}\left[\varphi_0{+}h(t,x){+}i\varpi(t,x)\right]$, with $h$ the Higgs field, and $\varpi$ the Goldstone field. Then, the quadratic free-energy density perturbation is
\begin{equation}\label{quadraticklein}
2\Delta\mathfrak{F}=(\partial_t h)^2+(\partial_x h)^2+m^2 h^2 +(\partial_t \varpi)^2 +(\partial_x \varpi)^2\, ,
\end{equation}
with Higgs mass $m^2=2g \varphi_0^2$,
while the linearized equations of motion read
\begin{equation}\label{linearizeklein}
\begin{split}
& \partial_t^2 h- \partial_x^2 h +m^2 h+\tau^{-1} \partial_t h+2\mu \partial_t\varpi=0 \, ,\\
& \partial_t^2 \varpi- \partial_x^2 \varpi +\tau^{-1} \partial_t\varpi-2\mu \partial_t h=0 \, .\\
\end{split} 
\end{equation}
Clearly, the above system does not have the standard form \eqref{eq:kinetic}, because its equations of motion are of second order. However, we can easily recast them into a first-order system at the price of introducing some redundancy. In particular, if we define the degree of freedom $\Psi\equiv [\Psi_1,\Psi_2,\Psi_3,\Psi_4,\Psi_5]=[mh,\partial_x h,\partial_t h,\partial_x \varpi,\partial_t \varpi]^T$, then we can set $\mathcal{H}=\mathbb{C}^5$, and the Onsager inner product arising from \eqref{quadraticklein} is just the Euclidean inner product $(\Phi,\Psi)=\Phi^\dagger \Psi$. Then, we can interpret \eqref{linearizeklein} as the equations of motion for $\Psi_3$ and $\Psi_5$ respectively, while the other equations of motion can be constructed exploiting the definition of the variables, e.g. $\partial_t \Psi_1=m\partial_t h=m\Psi_3$, and $\partial_t \Psi_2=\partial_t \partial_x h=\partial_x \partial_t h=\partial_x \Psi_3$. Hence, we obtain a system of the form \eqref{eq:kinetic}, with
\begin{equation}
\V=\begin{bmatrix}
0 & 0 & 0 & 0 & 0 \\
0 & 0 & -1 & 0 & 0 \\
0 & -1 & 0 & 0 & 0 \\
0 & 0 & 0 & 0 & -1 \\
0 & 0 & 0 & -1 & 0 \\
\end{bmatrix} \, , \qquad \qquad \qquad \s=\begin{bmatrix}
0 & 0 & -m & 0 & 0 \\
0 & 0 & 0 & 0 & 0 \\
m & 0 & \tau^{-1} & 0 & 2\mu \\
0 & 0 & 0 & 0 & 0 \\
0 & 0 & -2\mu & 0 & \tau^{-1} \\
\end{bmatrix} \, .
\end{equation}
Once again, the antisymmetric couplings in $\s$ are consistent with Onsager--Casimir reciprocity. In fact, under PT, one has $\varphi(x^\mu)\to\varphi^*(-x^\mu)$, which causes $h$ and $\partial_t\varpi$ to be PT-even, while $\partial_t h$ is PT-odd.

We remark that treating $\Psi_1=mh$ and $\Psi_2=\partial_x h$ as independent variables gives rise to a Coulomb-type constraint equation, $\partial_x\Psi_1=m\Psi_2$. If one were to ignore this constraint, one would find that $\partial_t\Psi_1=m\Psi_3$ and $\partial_t\Psi_2=\partial_x\Psi_3$ can be combined to give $\partial_t(\partial_x\Psi_1-m\Psi_2)=0$, resulting in an additional mode with $i\omega=0$ for all $k$. In the following analysis, we discard this mode by imposing the constraint on the initial data.

\subsection{Excitation spectrum at zero wavenumber}

At $k=0$, the quasi-normal frequencies of the system correspond to the eigenvalues of $\s$, and are solutions of the characteristic equation
\begin{equation}\label{cubichiggs}
\det(i\omega-\s)=(i\omega)^2 \left[(i\omega)^3-2\tau^{-1}(i\omega)^2+(\tau^{-2}{+}m^2{+}4\mu^2)i\omega-m^2\tau^{-1}\right]=0 \, .
\end{equation}

The characteristic equation has two roots with $i\omega=0$. One corresponds to a spurious mode associated with the constraint, which must be discarded, while the other represents the gapless Goldstone excitation. The remaining three roots, determined by the cubic polynomial, are generically non-hydrodynamic (unless $\tau^{-1}$ or $m$ vanishes). Thus, the Goldstone mode is the only hydrodynamic excitation and, since it is invariant under spatial reflection, must have a diffusive dispersion relation at finite wavenumber\footnote{\label{footnotegolrdstonephonons}In an isolated superfluid, the Goldstone excitations associated with $U(1)$ symmetry breaking are two, and have phononic dispersion relations at finite wavenumber, $i\omega = \pm c_s ik+\mathcal{O}(k^2)$. In our setup, one hydrodynamic conservation law is absent because the term $\tau^{-1}(\partial_t +i\mu)\varphi$ in \eqref{kleingordondissipative} causes the superfluid to exchange particles with the bath over a timescale $\tau$, leading to a relaxation of $\partial_t \varpi$. It is possible to construct dissipative particle-conserving models, but they would require the introduction of dynamical normal degrees of freedom, which would considerably complicate the treatment without modifying the essence of the mechanisms we are examining here.}. The non-hydrodynamic modes are more difficult to interpret, as they generally involve a combination of dissipation (through $\tau^{-1}$), Higgs oscillations (through $m$), and mixing between the Goldstone and Higgs fields (through $\mu$). To disentangle these effects, we will consider two limiting scenarios: the low-density limit ($\mu \ll m,\tau^{-1}$) and the non-dissipative limit ($\tau^{-1}\ll m,\mu$).

In the low-density limit, the Goldstone field $\varpi$ and the Higgs field $h$ decouple. The quasi-normal modes of the Goldstone sector are $i\omega=0$ (the gapless mode) and a gapped mode $i\omega=\tau^{-1}$, which describes relaxation of the condensate's charge-density fluctuations induced by the bath (see footnote \ref{footnotegolrdstonephonons}). The Higgs sector, instead, contains two physical excitations, given by
\begin{equation}
i\omega=\dfrac{1\pm \sqrt{1-(2m\tau)^2}}{2\tau} \, .
\end{equation}
This reflects the fact that the Higgs field behaves as a damped harmonic oscillator, with frequency $m$ determined by the shape of the Mexican-hat potential, and damping rate $\tau^{-1}$.

In the non-dissipative limit, the particle number is conserved, and the cubic \eqref{cubichiggs} provides an extra root $i\omega=0$. Therefore, in this case, there are two Goldstone modes which, at finite $k$, acquire a phononic dispersion relation. The remaining two modes have real frequency,
\begin{equation}
\omega=\pm \sqrt{m^2+4\mu^2} \, ,
\end{equation}
and may be interpreted as Higgs excitations (even though they mix $h$ and $\varpi$).

\subsection{Excitation spectrum at finite wavenumber}

At finite wavenumber, the spectrum is given by $i\omega\in \text{Spectrum}(\s+ik\V)$. In the low-density limit, this gives
\begin{equation}
i\omega^g_{\pm}=\dfrac{1\pm \sqrt{1-(2k\tau)^2}}{2\tau} \, , \qquad \qquad \qquad i\omega^h_{\pm}=\frac{1\pm \sqrt{1-(2m\tau)^2 -(2k\tau)^2}}{2 \tau} \, ,
\end{equation}
where $\omega^g_{\pm}$ are the quasi-normal frequencies of the Goldstone sector, while $\omega^h_{\pm}$ are those of the Higgs sector. The Goldstone field obeys the telegraph equation, with diffusivity $\mathfrak{D}=\tau$, and its modes transition from overdamped to propagating at $2k\tau=1$. The Higgs field instead obeys a damped Klein-Gordon equation, whose modes transition from overdamped to propagating at $2k\tau=\sqrt{1-(2m\tau)^2}$ if $2m\tau\leq 1$, and are oscillatory for all $k$ if $2m\tau>1$.

In the non-dissipative limit, the dispersion relations are instead
\begin{equation}
\begin{split}
\omega^g_\pm ={}& \pm \sqrt{\dfrac{4 \mu ^2+m^2}{2}} \sqrt{1+\dfrac{2 k^2}{4 \mu ^2+m^2}-\sqrt{1+\dfrac{16\mu ^2 k^2}{\left(4 \mu ^2+m^2\right)^2}}}\, , \\
\omega^h_\pm ={}& \pm \sqrt{\dfrac{4 \mu ^2+m^2}{2}} \sqrt{1+\dfrac{2 k^2}{4 \mu ^2+m^2}+\sqrt{1+\dfrac{16 \mu ^2 k^2}{\left(4 \mu ^2+m^2\right)^2}}} \, . \\
\end{split}
\end{equation}
Here, all eigenfrequencies are real. The Goldstone modes $\omega^g_\pm$ are phononic at small $k$, with speed of sound squared $c_s^2=(1+4\mu^2/m^2)^{-1}\leq 1$. At short wavelengths, both the Goldstone and Higgs branches approach the relativistic dispersion relation $\omega/k\to\pm 1$.

\section{How Non-Normality Can Dramatically Enhance Transport}
\label{sec:enhancement}

Having discussed how $[\s, \s^\dagger]\neq0$ can naturally arise in physical systems, we now turn to the central question of this paper: how does non-normality affect hydrodynamic transport? As we shall see, while in the normal case the magnitude of transport coefficients is controlled by the relaxation and the maximum propagation speed, non-normality can lead to anomalously large transport coefficients despite a finite relaxation gap and relativistic causality.

\subsection{The central mechanism}

The role of non-normality in enhancing transport coefficients can be understood through a simple calculation.

Suppose that $\mathcal{H}=\mathbb{C}^{1+N}$, and that the system has a single diffusive mode. Without loss of generality, we can take the corresponding eigenstate at $k=0$ to be $e_0=[1,0,0,...,0]^T$. Since the constant function $\Psi(t,x)=e_0$ must be a solution of \eqref{eq:kinetic}, we have $\s e_0=0$. Consequently, $(e_0,(\s^\dagger+\s)e_0)=(\s e_0,e_0)+(e_0,\s e_0)=0$. However, the second law of thermodynamics requires $\s^\dagger+\s\geq 0$, which implies $(\s^\dagger+\s)e_0=0$, and hence $\s^\dagger e_0=0$. Thus, although non-Hermitian operators generally require a biorthogonal formulation in terms of left and right eigenvectors \cite{Ashida_2020}, the two zero modes coincide in our setting. We can therefore define the hydrodynamic and non-hydrodynamic projections as ordinary orthogonal projections, $\mathbb{P}=e_{0}(e_{0},\cdot)$, $\mathbb{P}_{\perp}=1-\mathbb{P}$.

We therefore have the following block representation
\begin{equation}\label{blocmmatrix}
\V = \left[
\begin{array}{c|c}
0 & (\chi,\cdot) \\ \hline
\chi & \V_\perp
\end{array}
\right]
\, , \qquad \qquad\qquad
\s = \left[
\begin{array}{c|c}
0 & 0 \\ \hline
0 & \s_\perp
\end{array}
\right] \, ,
\end{equation}
where $(e_0,\V e_0)$ has been set to zero by assuming spatial reflection invariance of the background state. Thus, the linear Euler current vanishes. In \eqref{blocmmatrix}, $\V_\perp$ and $\s_\perp$ are the compressions of $\V$ and $\s$ to the non-conserved sector, i.e. the non-hydrodynamic subspace $\mathcal{H}_{\perp}=\mathbb{P}_{\perp}\mathcal{H}$, while $\chi$ describes the coupling between gradients of the conserved density and the non-conserved degrees of freedom. More precisely, $\chi=\mathbb{P}_{\perp}\mathbb{V}e_{0}$ is the current coupling vector. The same vector also determines the contribution of the latter to the conserved current, as a consequence of $\V=\V^\dagger$ (which ultimately follows from Onsager reciprocity). Note that $\s_\perp$ is necessarily invertible in finite dimensions, since otherwise there would be additional zero-frequency modes.\footnote{This statement refers to our choice of $\mathcal{H}$ as the space of local, linearized perturbations, rather than the full microscopic operator algebra. Although conservation of a total charge $Q$ implies conservation of arbitrary functions $f(Q)$, these are generally nonlocal observables, not additional independent local conserved quantities. At the level of variations of the macroscopic charge, $\delta f(Q)=f'(Q_{0})\delta Q+\mathcal{O}(\delta Q^{2})$ about its equilibrium value $Q_{0}$. The uniqueness of the zero mode is thus an assumption about the local sector retained in our description.} However, invertibility alone does not guarantee relaxation, since $\s_\perp$ may have purely imaginary eigenvalues. We therefore assume that the non-conserved sector has a finite relaxation gap, defined as $\tau^{-1}=\min_n\mathrm{Re}(i\omega_n)>0$, where $i\omega_n$ are the eigenvalues of $\s_\perp$. In an infinite-dimensional Hilbert space, where the spectrum may contain continuous components, the minimum is understood as the infimum over the full spectrum, namely
$\Delta=\inf_{\lambda\in\sigma(\s_\perp)}\mathrm{Re}\lambda>0$.

It is useful to distinguish the relaxation gap $\tau^{-1}$ from the \emph{symmetrized relaxation gap} of the non-hydrodynamic relaxation operator $\Delta_{\mathrm{s}}=\lambda_{\min}(\mathbb{H}_{\perp,\mathrm{s}})\geq0$. For $k\in \mathbb{R}$, the streaming term $ik\mathbb{V}_{\perp}$ does not contribute to the time derivative of the squared norm. If $f(t)=e^{-t(\s_{\perp}+ik\V_{\perp})}f(0)$, then
\begin{equation}
\frac{d}{dt}\|f(t)\|^{2}=-2(f(t),\mathbb{H}_{\perp,\mathrm{s}} f(t))\leq-2\Delta_{\mathrm{s}}\|f(t)\|^{2}\,.
\end{equation}
It follows that
\begin{equation}
\left\|e^{-t(\s_{\perp}+ik\mathbb{V}_{\perp})}\right\|\leq e^{-\Delta_{\mathrm{s}}t}\,,\qquad t\geq0\,.
\end{equation}
For a normal relaxation operator, one can show $\Delta_{\mathrm{s}}=\tau^{-1}$. In general, however, $\Delta_{\mathrm{s}}\leq \tau^{-1}$, as follows by evaluating the quadratic form of $\mathbb{H}_{\mathrm{s}}$ on any normalized eigenvectors of $\mathbb{H}_{\perp}$. In particular, the symmetrized relaxation gap can vanish even when the relaxation gap is finite.

Introducing the decomposition $\Psi=(e_0,\Psi)e_0+\Psi_\perp\equiv \rho e_0+\Psi_\perp$, the system \eqref{eq:kinetic} becomes
\begin{equation}\label{diffusiongeneralnoneq}
\begin{split}
&\partial_t \rho +\partial_x (\chi,\Psi_\perp)=0 \, , \\
&(\partial_t +\V_\perp\partial_x+\s_\perp)\Psi_\perp=-\chi \partial_x \rho \, .
\end{split}
\end{equation}
The first equation is the conservation law for the density $\rho$, with associated current $J=(\chi,\Psi_\perp)$. The second describes the evolution of the non-conserved degrees of freedom, driven by the source $-\chi\partial_x\rho$. Assuming that initial transients have disappeared, we can solve the second equation with initial data in the far past to obtain an exact expression for the current:
\begin{equation}
J=-\int_0^\infty (\chi,e^{-(\V_\perp\partial_x+\s_\perp)s}\chi)\,\partial_x\rho(t-s)\,ds \, .
\end{equation}
In the hydrodynamic limit, the term $\V_\perp\partial_x$ in the exponent is of higher order in spatial gradients and can be neglected at leading order. Moreover, the density varies slowly compared with the relaxation timescale of the non-conserved sector, so that $\partial_x\rho(t-s)\approx\partial_x\rho(t)$. To make this approximation more precise, let us introduce the memory kernel \cite{Mori:1965oqj, Kubo2012StatisticalPhysicsII}
\begin{equation}
    \mathfrak{M}(k,t)=(\chi,e^{-t(\s_\perp+ik\V_\perp)}\chi)\,,\qquad \mathfrak{M}(t)=\mathfrak{M}(0,t).
\end{equation}
The preceding estimate implies $|\mathfrak{M}(k,t)|\leq\|\chi\|^2e^{-\Delta_{\mathrm{s}}t}$. Therefore, the symmetrized relaxation gap bounds the decay of the memory kernel. Whenever $\Delta_{\mathrm{s}}>0$, the memory decays at least as fast as this exponential envelope, so the Markovian approximation is controlled on timescales much longer than $\Delta_{\mathrm{s}}^{-1}$ and length scales much larger than $w/\Delta_{\mathrm{s}}$, where $w=\|\mathbb{V}\|$. If $\Delta_{\mathrm{s}}=0$, exponential relaxation at fixed finite $N$ still follows at $k=0$ from the positive relaxation gap, but there is no such uniform estimate from the symmetrized relaxation gap. We thus recover Fick's law, $J=-\mathfrak{D}\partial_x\rho$, with diffusivity
\begin{equation}
\mathfrak{D}=\int_0^\infty (\chi,e^{-\s_\perp s}\chi)\,ds=\int_0^\infty \mathfrak{M}(s)\,ds \, ,
\end{equation}
This equation is equivalent to the standard formula $\mathfrak{D}=(\chi,\s_\perp^{-1}\chi)$, but has a more transparent physical interpretation. A gradient of $\rho$ at time $t-s$ induces a non-equilibrium fluctuation proportional to $\chi$. To leading order in spatial gradients, this fluctuation evolves into $e^{-\s_\perp s}\chi$ at time $t$, and contributes to the current through its projection onto $\chi$. The current is therefore the cumulative contribution of fluctuations generated at all previous times. The magnitude of the diffusivity depends on how strongly these fluctuations contribute to the current throughout their relaxation.

Setting $u=\mathbb{H}_{\perp}^{-1}\chi$, we have $\operatorname{Re}(\chi,\mathbb{H}_{\perp}^{-1}\chi)=(u,\mathbb{H}_{\perp,\mathrm{s}}u)\geq0$. Here and below, the diffusivity is understood as the real dissipative coefficient (the matrix element itself is real for real kinetic data). Therefore, if $\Delta_{\mathrm{s}}>0$, the memory bound gives
\begin{equation}
0\leq\mathfrak{D}\leq\frac{\|\chi\|^{2}}{\Delta_{\mathrm{s}}}\leq\frac{w^{2}}{\Delta_{\mathrm{s}}}.
\end{equation}
Moreover, $\Delta_{\mathrm{s}}\|u\|^{2}\leq\operatorname{Re}(u,\mathbb{H}_{\perp}u)\leq\|u\|\|\mathbb{H}_{\perp}u\|$ implies $\|\mathbb{H}_{\perp}^{-1}\|\leq \Delta_{\mathrm{s}}^{-1}$. Thus, as we will see below, the Neumann expansion of the constitutive relation is guaranteed to converge for $|\omega|+w|k|<\Delta_{\mathrm{s}}$.

These estimates highlight two factors that determine the memory integral: the initial amplitude of the current autocorrelation and the time over which the current retains memory of its initial excitation, including cancellations due to oscillations. Since $\mathfrak{M}(0)=\|\chi\|^{2}\leq w^{2}\leq1$, causality bounds the former. At fixed current norm, an enhancement of the diffusivity must therefore originate from the \emph{temporal structure} of the memory kernel. We now ask how large this enhancement can be when the relaxation gap is kept fixed.

Now, suppose that $\s_\perp$ is normal. Then, it is unitarily diagonalizable, and we can write $\s_\perp=\sum_n i\omega_n\PN_n$, where $i\omega_n\in\mathbb{C}$ are the eigenvalues and $\PN_n$ form a complete family of orthogonal eigenprojectors in $\mathcal{H}_{\perp}$ ($\PN_n\PN_m=\delta_{nm}\PN_n$, $\PN_n=\PN_n^\dagger$, $\sum_n\PN_n=1_\perp$). Using the relaxation gap $\tau^{-1}$ defined above, we obtain
\begin{equation}\label{zetan}
\mathfrak{D}
=\mathrm{Re}\sum_n\int_0^\infty(\chi,\PN_n\chi)e^{-i\omega_n s}\,ds \leq\sum_n\int_0^\infty(\chi,\PN_n\chi)e^{-\mathrm{Re}(i\omega_n)s}\,ds \leq\sum_n\int_0^\infty(\chi,\PN_n\chi)e^{-s/\tau}\,ds
=\tau\|\chi\|^2 \, .
\end{equation}
Thus, the diffusivity is bounded by the inverse relaxation gap $\tau$ and the strength of the coupling $\chi$. The latter is itself constrained by causality, since $\|\chi\|\leq\|\V\|\leq1$. In the normal case, therefore, a finite relaxation gap prevents the diffusivity from becoming arbitrarily large. Related estimates can also constrain higher-order transport coefficients and the convergence of the hydrodynamic gradient expansion.

There is also a complementary lower bound. Since $\mathbb{H}_{\mathrm{s}}\geq \tau^{-1}$ for a normal relaxation operator, the identity above gives $\mathfrak{D}\geq \|u\|^{2}/\tau$. Hence, for a given gapped normal operator, the diffusivity cannot vanish unless $\chi=0$. Note that this does not imply a uniform positive lower bound at fixed $\|\chi\|$ and $\tau$, since the stationary response $u$ can become arbitrarily small if the current couples to modes with arbitrarily large $|\omega_{n}|$. If $\|\mathbb{H}_{\perp}\|$ is also bounded, then we obtain the uniform positive lower bound $\mathfrak{D}\geq\|\chi\|^{2}/(\tau\|\mathbb{H}_{\perp}\|^{2})$.

When $\s_\perp$ is non-normal, the above arguments break down in two distinct ways. First, $\s_\perp$ may fail to be diagonalizable. In this case, the matrix exponential contains terms of the form $e^{-i\omega_n s}$ multiplied by polynomials in $s$, originating from nontrivial Jordan blocks. These polynomial factors can enhance the time integral, even when all eigenvalues remain separated from the origin.
Second, $\s_\perp$ may be diagonalizable but still non-normal, meaning that its eigenvectors form a complete but non-orthogonal basis. In this case, its spectral projectors $\PN_n$ are generally non-normal, i.e. they are oblique projectors whose norms $\|\PN_n\|$ can be arbitrarily large, so the coefficients $(\chi,\PN_n\chi)$ need not be real or non-negative. Repeating the calculation leading to \eqref{zetan}, we are now left with
\begin{equation}
\mathfrak{D}\leq\tau\sum_n|(\chi,\PN_n\chi)| \, .
\end{equation}
Although the coefficients $(\chi,\PN_n\chi)$ still sum to $\|\chi\|^2$, their absolute values can have a much larger sum. Consequently, the relaxation gap alone no longer provides a useful upper bound on the diffusivity.

To illustrate these two mechanisms, we now construct two families of models in which the dimension of $\mathcal{H}$ increases while the non-hydrodynamic relaxation gap remains fixed and the diffusivity diverges. In the first family, $\s_\perp$ is strongly defective; in the second, it is diagonalizable but highly non-normal. In both cases, we will compute the memory kernel explicitly to show how the temporal structure of memory kernel changes with the number of degrees of freedom.

\subsection{A non-diagonalizable model with RTA-like relaxation}

\begin{figure}[h!]
    \centering
\includegraphics[width=0.45\linewidth]{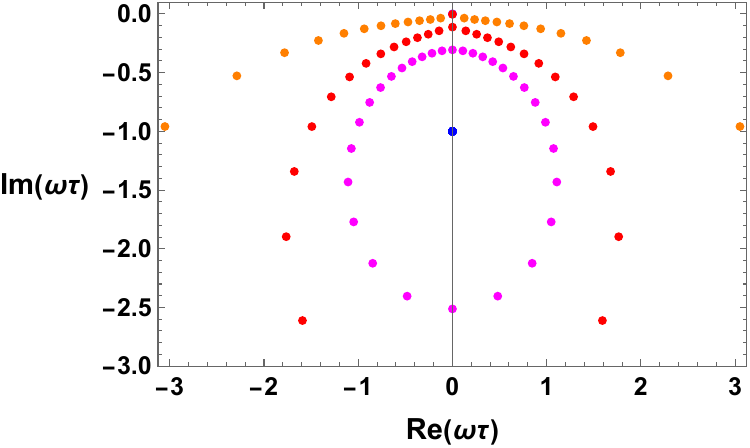}\hspace{0.5cm}
\includegraphics[width=0.435\linewidth]{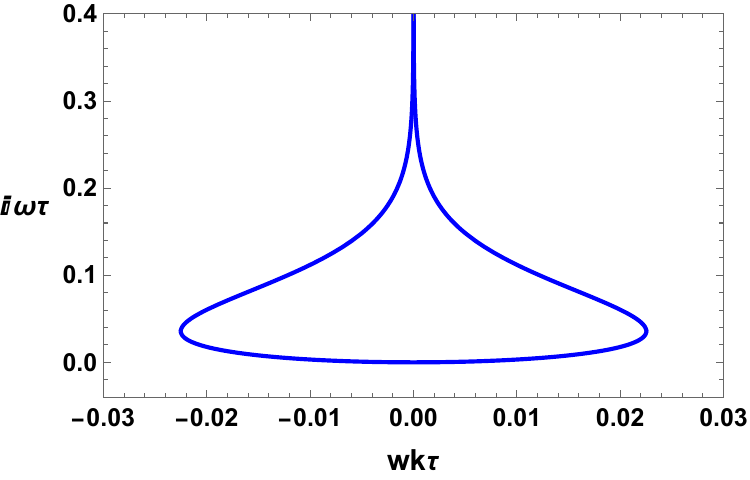}
\caption{Excitation spectrum of model \eqref{rtacrazymodel} for $N=30$ non-equilibrium degrees of freedom. \textit{Left panel}: Quasi-normal frequencies at $wk\tau=0$ (blue), $0.0001$ (magenta), $0.01$ (red), and $10$ (orange). The non-hydrodynamic modes rapidly expand into an approximate circle (the larger $N$, the faster the expansion), and many of them accumulate very close to the real axis. \textit{Right panel}: The hydrodynamic mode collides with an over-damped non-hydrodynamic mode at $wk\tau\approx \pm 0.0225$, after which they both become propagating. The larger $N$, the earlier the collision takes place (e.g., for $N=1000$, it happens at $wk\tau\approx 0.00068$). Hence, in the limit $N\to \infty$, the range of applicability of hydrodynamics shrinks to zero. }
    \label{fig:RTAcrazy}
\end{figure}

Working in $\mathcal{H}_\perp=\mathbb{C}^N$, we consider the following model (with $\tau>0$ and $0< w\leq 1$):
\begin{equation}\label{rtacrazymodel}
\s_\perp= \tau^{-1}\begin{bmatrix}
1 & -2 & 2 & -2 & 2  & \dots \\
0 & 1 & -2 & 2 & -2 &   \dots \\
0 & 0 & 1 & -2 & 2 &    \dots \\
0 & 0 & 0 & 1 & -2 &    \dots \\
0 & 0 & 0 & 0 & 1 &    \dots \\
\vdots & \vdots & \vdots &  \vdots & \vdots &  \ddots \\
\end{bmatrix}\, , \qquad \qquad \qquad \chi=\dfrac{w}{\sqrt{N}}\begin{bmatrix}
1 \\
1 \\
1 \\
1 \\
1 \\
\vdots \\
\end{bmatrix} \, , \qquad \qquad \qquad \V_\perp=0 \, .
\end{equation}
This model is consistent with the second law, since $\s_\perp^\dagger+\s_\perp=2\tau^{-1}X (X,\cdot)\geq 0$, where $X=[1,-1,1,-1,...]^T$. Moreover, the model is causal since $\|\V\|=w\leq 1$. For $N>1$, the symmetric part has rank one and hence $\Delta_{\mathrm{s}}=0$, although the relaxation gap remains $\tau^{-1}$. The operator $\s_\perp$ has a single eigenvalue, $\tau^{-1}$, with multiplicity $N$. Hence, at $k=0$, its spectrum is indistinguishable from that of RTA kinetic theory. However, since $\s_\perp$ is non-diagonalizable, the dynamics is profoundly different. In particular, $e^{-\s_\perp t}$ contains terms proportional to $t^a e^{-t/\tau}$, with $a$ ranging from $0$ to $N-1$. Hence, even though the Onsager norm of the state cannot increase (due to the second law), these polynomial factors can substantially delay exponential relaxation at large $N$. This also causes the spectrum at finite $k$ to differ dramatically from that of ordinary kinetic theory \cite{RomatschkeCutsandPoles:2015gic}, as illustrated in figure \ref{fig:RTAcrazy}.

Let us calculate the diffusivity of this model. Let $\Sn$ be the $N$-dimensional canonical nilpotent matrix, defined by $\Sn_{jk}=\delta_{k,j+1}$. Since $\Sn^N=0$, we find that
\begin{equation}
\s_\perp=\tau^{-1}(1-\Sn)(1+\Sn)^{-1}=\tau^{-1}(1-\Sn)\sum_{r=0}^{N-1}(-\Sn)^r=\tau^{-1}\left[1+2\sum_{r=1}^{N-1}(-\Sn)^r\right] \, .
\end{equation}
Therefore,
\begin{equation}
\s_\perp^{-1}=\tau(1+\Sn)(1-\Sn)^{-1}=\tau(1+\Sn)\sum_{r=0}^{N-1}\Sn^r=\tau\left[1+2\sum_{r=1}^{N-1}\Sn^r\right] \, .   
\end{equation}
Plugging this expression into the formula for the diffusivity, $\mathfrak{D}=(\chi,\s_\perp^{-1}\chi)$, we obtain
\begin{equation}
\mathfrak{D}=Nw^2 \tau \, .
\end{equation}
This diffusivity exceeds by a factor of $N$ the upper bound $\mathfrak{D}\leq w^2\tau$ valid for self-adjoint kinetic theories with the same non-hydrodynamic gap $\tau^{-1}$ and maximal information speed $w$ [see equation \eqref{zetan}]. This violation becomes arbitrarily large as the number of degrees of freedom $N$ goes to infinity.

More precisely, we remark that it is the number of non-hydrodynamic degrees of freedom \emph{participating in transport} that matters here. For the same relaxation operator but an arbitrary current coupling $\chi=[\chi_{1},\chi_{2},\cdots,\chi_{N}]^{T}$ of norm $w$, the symmetric part of the inverse gives
\begin{equation}
\mathfrak{D}=\tau\left[\sum_{j=1}^{N}|\chi_{j}|^{2}+2\,\mathrm{Re}\sum_{i<j}\chi_{i}^{*}\chi_{j}\right]=\tau\left|\sum_{j=1}^{N}\chi_j\right|^{2}\leq n_\chi w^{2}\tau,
\end{equation}
where $n_\chi$ is the number of nonzero components of $\chi$ in the basis of \eqref{rtacrazymodel}. Equality holds when these components have the same magnitude and phase. In our model, the current couples coherently to all $N$ degrees of freedom, saturating this bound.

\begin{figure}
    \centering
    \includegraphics[width=0.45\linewidth]{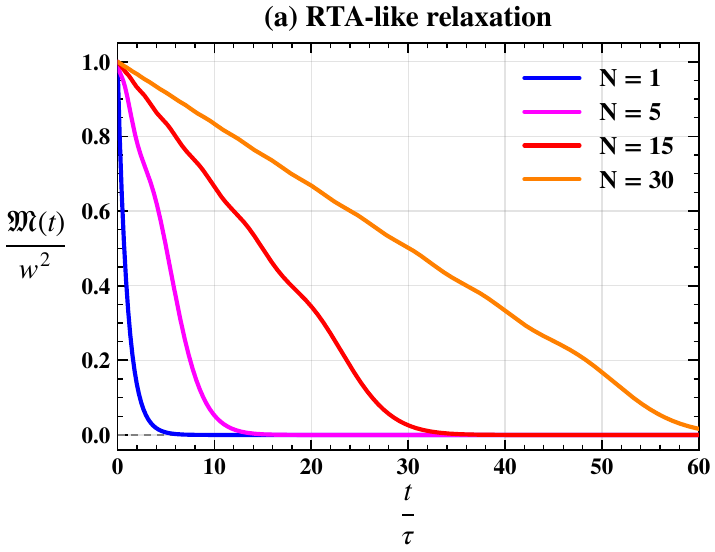}\hspace{0.5cm}
    \includegraphics[width=0.45\linewidth]{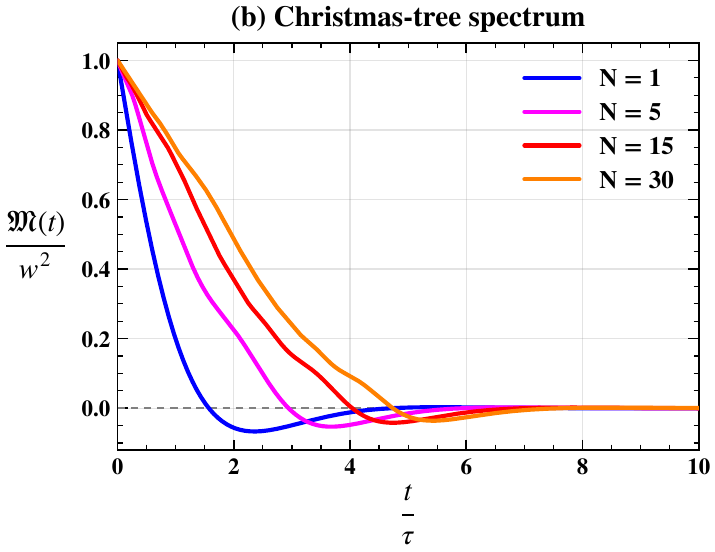}
    \caption{\textit{Left panel}: RTA-like relaxation model. The memory kernel develops an increasingly long tail as the number of participating non-hydrodynamic degrees of freedom increases, while its initial amplitude remains fixed. \textit{Right panel}: Christmas-tree spectrum model. The memory kernel acquires increasingly pronounced oscillatory structure and a slower decay, leading to a logarithmic enhancement of the diffusivity.}
    \label{fig:memory}
\end{figure}

To see how this enhancement arises in the time domain, note that $\mathbb{S}^{N}=0$ allows us to use the generating function of the generalized Laguerre polynomials, $\sum_{r\geq0}L_{r}^{(-1)}(z)q^{r}=\exp[-zq/(1-q)]$. Setting $q=-\mathbb{S}$ and $z=2t/\tau$, we obtain
\begin{equation}
e^{-\mathbb{H}_{\perp}t}=e^{-t/\tau}\sum_{r=0}^{N-1}(-1)^{r}L_{r}^{(-1)}(2t/\tau)\mathbb{S}^{r}.
\end{equation}
Since $(\chi,\mathbb{S}^r\chi)=w^{2}(N-r)/N$, the memory kernel reads
\begin{equation}
\frac{\mathfrak{M}(t)}{w^{2}}=\frac{e^{-t/\tau}}{N}\sum_{r=0}^{N-1}(N-r)(-1)^{r}L_{r}^{(-1)}(2t/\tau).
\end{equation}
For $N=1$, we recover the usual RTA exponential. As $N$ increases, the current retains memory of its initial excitation over increasingly long times, despite the fixed eigenvalue $\tau^{-1}$ and the fixed initial amplitude $w^{2}$ [see Figure \ref{fig:memory}]. The time integral of this kernel is precisely $Nw^{2}\tau$.

\subsection{A diagonalizable non-normal model with Christmas-tree spectrum}

For our second example, let us take
$\mathcal{H}_\perp=\mathbb{C}^{2N}$, and group the non-equilibrium degrees of freedom into $N$ pairs $\{\Psi_a^L,\Psi_a^R\}_{a=1}^N$. Then, we consider the following model (again, with $\tau>0$ and $0<w\leq 1$):
\begin{equation}
(\s_\perp^{-1})_{ab}=\tau\begin{cases}
\dfrac{1}{2a}\begin{bmatrix}
1 & 1 \\
-1 & 1 \\
\end{bmatrix} , & a=b, \\[4mm]
\dfrac{1}{\sqrt{ab}}\begin{bmatrix}
1 & 0 \\
0 & 1 \\
\end{bmatrix}, & a<b, \\
0, & a>b, \\
\end{cases} \qquad \qquad \qquad \chi_a=\dfrac{w}{\sqrt{\displaystyle\sum_{b=1}^N \dfrac{1}{b}}}\begin{bmatrix}
1/\sqrt{a} \\
0 \\
\end{bmatrix}\, , \qquad \qquad \qquad \V_\perp=0 \, .
\end{equation}
This model is causal, since $\|\V\|\,{=}\,w$.
The spectrum at $k\,{=}\,0$ can be determined by solving $\det [\s_\perp^{-1}{-}(i\omega)^{-1}]\,{=}\,0$. This gives $i\omega_a^\pm=a(1\pm i)/\tau$, which are arranged in the same Christmas-tree pattern as the zero-wavenumber poles of the holographic $R$-current correlator in strongly coupled thermal $\mathcal{N}=4$ supersymmetric Yang--Mills theory~\cite{PhysRevD.72.086009,Grozdanov_2019}. Since there are as many distinct eigenvalues as the number of dimensions, $\s_\perp$ is diagonalizable. To prove that it fulfills the second law of thermodynamics, we observe that $\s_\perp +\s_\perp^\dagger=\s_\perp^\dagger(\s_\perp^{-\dagger}+\s_\perp^{-1})\s_\perp$, where $\s_\perp^{-\dagger}+\s_\perp^{-1}=\tau X^L(X^L,\cdot)+\tau X^R(X^R,\cdot)$, with $X^L_a=\frac{1}{\sqrt{a}}[1,0]^T$ and $X^R_a=\frac{1}{\sqrt{a}}[0,1]^T$. This representation allows us to straightforwardly compute the diffusivity:
\begin{equation}
\mathfrak{D}=\left(\chi,\dfrac{\s_\perp^{-1}+\s_\perp^{-\dagger}}{2} \chi\right)=\dfrac{\tau}{2} |(X^L,\chi)|^2=\dfrac{\tau w^2}{2} \sum_{a=1}^N \dfrac{1}{a} \, \, \stackrel{\text{Large }N}{\longrightarrow} \, \, \dfrac{\gamma {+}\ln N}{2} w^2 \tau \, ,
\end{equation}
with $\gamma\approx 0.577$ the Euler-Mascheroni constant. Again, we see that, as the number of degrees of freedom increases, the diffusivity blows up, albeit more slowly than in the previous model. The radius of convergence of hydrodynamics also shrinks for increasing $N$.

As in the first model, $\Delta_{\mathrm{s}}=0$ for $N>1$ (the symmetric part has rank two), even though the relaxation gap is $\tau^{-1}$. To calculate the memory kernel, we represent each pair of real variables by the complex variable $\Psi_{a}^{L}+i\Psi_{a}^{R}$. In this representation, the dimensionless inverse relaxation operator $B=\mathbb{H}_{\perp}^{-1}/\tau$ is upper triangular, with $B_{aa}=d_{a}=(1-i)/(2a)$ and $B_{ab}=1/\sqrt{ab}$ for $a<b$. Let $h_{N}=\sum_{a=1}^{N}a^{-1}$ and $v_{a}=1/\sqrt{a}$. The dimensionless memory kernel is
\begin{equation}
\frac{\mathfrak{M}(t)}{w^{2}}=\frac{1}{h_{N}}\operatorname{Re}(v,e^{-(t/\tau)B^{-1}}v).
\end{equation}
Solving $(1+pB)x=v$ recursively from $a=N$ to $a=1$ yields
\begin{equation}
1-p(v,x)=\prod_{a=1}^N\frac{1+p(d_a-1/a)}{1+pd_a}.
\end{equation}
Here $p$ is the dimensionless Laplace variable. Taking the residues of $(v,B(1+pB)^{-1}v)/h_{N}$ at $p=-1/d_{a}$ gives the following explicit expression
\begin{equation}
\frac{\mathfrak{M}(t)}{w^{2}}=\operatorname{Re}\left[\sum_{a=1}^{N}A_{a} e^{-a(1+i)t/\tau}\right],\qquad
A_{a}=\frac{1}{a h_N}\prod_{\substack{b=1\\b\neq a}}^{N}\frac{b+ia}{b-a}.
\end{equation}
Although no individual exponential decays more slowly than $e^{-t/\tau}$, their complex weights can become large and cancel at short times. In fact, $\sum_{a}A_{a}=1$, so the initial amplitude remains fixed. The increasing time integral $\mathfrak{D}=w^{2}\tau h_{N}/2$ is thus a collective effect of the non-orthogonal modes.

\subsection{The largest possible diffusion coefficient}

In the examples above, $\mathfrak{D}$ could only blow up in the limit where the number of degrees of freedom diverges. Indeed, we have the following universal bound, valid for all systems of the form \eqref{diffusiongeneralnoneq}:
\begin{equation}\label{TheUpperBound}
\mathfrak{D}=\left(\chi,\dfrac{\s_\perp^{-\dagger}+\s_\perp^{-1}}{2}\chi\right)\leq \|\chi\|^2 \left\|\dfrac{\s_\perp^{-\dagger}+\s_\perp^{-1}}{2}\right\| \leq w^2 \operatorname{tr}\left(\dfrac{\s_\perp^{-\dagger}+\s_\perp^{-1}}{2}\right)=w^2 \operatorname{Re}\operatorname{tr}(\s_\perp^{-1})\leq Nw^2\tau_g \, ,
\end{equation}
where $N=\dim\mathcal{H}_\perp$, $w=\|\V\|$, and $\tau_g^{-1}$ is the smallest \textit{magnitude} (modulus gap) of the non-hydrodynamic frequencies (not the smallest real part). In \eqref{TheUpperBound}, we have used the fact that $\s_\perp^{-\dagger}+\s_\perp^{-1}$ is Hermitian non-negative definite to replace its norm (the largest eigenvalue) with its trace (the sum of the eigenvalues). 
Moreover, in the final inequality, we have used the fact that, even when $\s_\perp^{-1}$ is non-diagonalizable, it still admits a Jordan canonical form, so its trace equals the sum of its eigenvalues, counted with algebraic multiplicity. These eigenvalues are the inverses of the eigenvalues $\lambda_n$ of $\s_\perp$, and for each of them we have $\operatorname{Re}(\lambda_n^{-1})\leq|\lambda_n^{-1}|\leq\tau_g$. One could instead define $\tau_g^{-1}$ as the smallest real part (as in \cite{serantes2026rigorousboundstransporthydrodynamic}), but the resulting bound would be less sharp.

We note that model \eqref{rtacrazymodel} saturates the upper bound \eqref{TheUpperBound}, showing that the factor $N$ is optimal. This has a rather remarkable consequence. Suppose that model \eqref{rtacrazymodel} (with $N$ finite but large) is a prescribed microscopic theory, with $w=1$. The transient hydrodynamic program \cite{Denicol_Relaxation_2011,Denicol2012Boltzmann,GavassinoNonHydro2022,Rocha:2023ilf} aims to construct hydrodynamic descriptions of a given microscopic system using much fewer degrees of freedom, in such a way that (a) the equations are causal and stable, (b) the first-order transport coefficients are correctly reproduced, and (c) the slowest non-hydrodynamic modes of the hydrodynamic description coincide with those of the microscopic system. In the case of model \eqref{rtacrazymodel}, this program cannot be achieved. In fact, it has been shown in \cite{serantes2026rigorousboundstransporthydrodynamic} that any causal and stable theory can be equivalently recast, for spectral purposes, in a form \eqref{eq:kinetic}. Consider then a reduced theory whose non-hydrodynamic frequencies all have magnitude at least $\tau^{-1}$, so that no additional slower frequency scale is introduced. The bound \eqref{TheUpperBound} gives $\mathfrak{D}\leq \tau N_\text{Hydro}$, where $N_\text{Hydro}$ is the number of non-hydrodynamic degrees of freedom of the reduced theory. However, the microscopic diffusivity is $\mathfrak{D}=N\tau$, so reproducing it requires $N_\text{Hydro}\geq N$. In other words, there exist non-normal kinetic theories for which no causal and stable transient-hydrodynamic description with fewer non-hydrodynamic degrees of freedom can simultaneously reproduce the microscopic diffusivity and preserve the relaxation gap.

\subsection{The smallest possible applicability range of hydrodynamics}

Consider again the system \eqref{diffusiongeneralnoneq}, possibly in the presence of an external source $Q$ on the right of the density conservation equation. Assuming a spacetime dependence of the form $\Psi,Q\propto e^{ikx-i\omega t}$, we have the following
system:
\begin{equation}
\partial_t \rho+\partial_x \underbrace{(\chi,\Psi_\perp)}_J=Q \, , \qquad \qquad\qquad (-i\omega+ik\V_\perp+\s_\perp)\Psi_\perp=-ik\chi \rho \, . 
\end{equation}
Solving the second equation for $\Psi_\perp$, and plugging the result into the conservation law, we obtain a constitutive relation $J=-ik(\chi,[\s_\perp+ik\V_\perp-i\omega]^{-1}\chi)\rho$.
Expanding the matrix inverse in Neumann series, we obtain the full gradient expansion of hydrodynamics in momentum space:
\begin{equation}
J=-ik \sum_{a=0}^\infty \left(\chi,[\s_\perp^{-1}(i\omega-ik\V_\perp)]^a \s_\perp^{-1} \chi\right) \rho \, .
\end{equation}
This series is guaranteed to converge whenever $\|\s_\perp^{-1}(i\omega-ik\V_\perp)\|<1$. This motivates us to introduce the characteristic timescale\footnote{For the maximal-accretive relaxation operators considered here, $\Delta_{\mathrm{ps}}>0$ is equivalent to bounded invertibility of $\s_\perp$, in which case $\tau_0=\|\s_\perp^{-1}\|$. We set $\tau_0=\infty$ when $\Delta_{\mathrm{ps}}=0$.}
\begin{equation}\label{eq:tau_0}
\tau_{0}=\|\s_\perp^{-1}\|=\frac{1}{\sigma_{\min}(\s_\perp)}=\frac{1}{\Delta_{\mathrm{ps}}}\,,
\end{equation}
where $\sigma_{\min}(\s_\perp)$ is the smallest singular value of the
non-hydrodynamic relaxation operator, and $\Delta_{\mathrm{ps}}$ is the zero-frequency pseudospectral gap \cite{doi:10.1137/S0036144595295284}. In an infinite-dimensional Hilbert space, $\sigma_{\min}(\s_\perp)$ is
understood as the minimum modulus $\inf_{\psi\in D(\s_\perp),\,\|\psi\|=1}\|\s_\perp\psi\|$.

Physically, $\tau_{0}$ quantifies the maximal stationary response of the non-hydrodynamic sector to an external forcing. Since $\|\s_\perp^{-1}(i\omega-ik\V_\perp)\|\leq\tau_{0}(|\omega|+w|k|)$, the hydrodynamic gradient expansion is guaranteed to converge whenever $(|\omega|+w|k|)\tau_{0}<1$. Thus, it is $\tau_{0}$, rather than the inverse modulus gap $\tau_{g}$ \cite{GavassinoLorentzian:2026seq}, that sets the timescale controlling the guaranteed convergence of the hydrodynamic gradient expansion. For a normal
relaxation operator, $\tau_{0}=\tau_{g}$. In the non-normal case, however, $\tau_0$ can be much larger than $\tau_g$, and hence a finite relaxation gap alone does not guarantee a well-behaved gradient expansion.

How large can $\tau_{0}$ become at fixed modulus gap? Theorem 6.3 and equation (6.11) of \cite{davies2006} give the sharp bound $\tau_g\leq\tau_{0}\leq\tau_g\cot\left(\frac{\pi}{4N}\right)$, and $N$ is the number of non-hydrodynamic degrees of freedom. This gives the following minimal guaranteed regime of validity of the hydrodynamic expansion
\begin{equation}
(|\omega|+w|k|)\tau_g<\tan\left(\frac{\pi}{4N}\right)\,.
\end{equation}
We see that, in the large-$N$ limit, this guaranteed range shrinks to zero.\footnote{If $\Delta_{\mathrm{s}}>0$, the estimate $\tau_0\leq \Delta_{\mathrm{s}}^{-1}$ derived above yields the additional sufficient condition $|\omega|+w|k|<\Delta_{\mathrm{s}}$, which is independent of the number of non-hydrodynamic degrees of freedom.} As we will show in the next section, the divergence of $\tau_{0}$ in the infinite-dimensional limit is also a necessary condition for the emergence of unbounded anomalous spreading, even when the relaxation gap of every finite-dimensional truncation remains fixed.

\section{Emergence of Superdiffusion from Non-Normality}
\label{sec:superdiffusion}

Our previous examples demonstrate that the diffusivity can become arbitrarily large as the number of non-hydrodynamic degrees of freedom increases, even though the relaxation gap remains fixed. Since $\mathfrak{D}=\int^{\infty}_{0}\mathfrak{M}(s)\,ds$, the continuously increasing diffusivity indicates that an increasingly large contribution from the current memory is accumulated over time. Since the unbounded enhancement of $\mathfrak{D}$ can only originate from the temporal structure of the memory kernel, we should expect that, as $N$ increases, the current correlation function becomes increasingly dominated by longer-lived modes. The above discussion motivates us to consider the following question. In the limit $N\to \infty$, can non-normality generate a non-integrable memory kernel even though every finite-dimensional truncation retains the same strictly positive relaxation gap? In that case, the diffusive fixed point would break down in the infrared, which gives rise to a new hydrodynamic universality class.

In this section, we investigate the physical mechanism of superdiffusive hydrodynamics induced by non-normality. We will show that, under suitable assumptions, this is impossible if $\mathbb{H}_{\perp}$ remains boundedly invertible at zero ($\Delta_{\mathrm{ps}}$ is strictly positive). We will then construct an infinite-dimensional non-normal kinetic model in which this condition fails and superdiffusion emerges. Our construction thus reveals a novel mechanism for superdiffusion enabled by non-normality, which we call \emph{hidden gaplessness}. Specifically, non-normality can conceal an emerging gapless non-hydrodynamic sector from the eigenvalue spectrum of every finite-dimensional truncation, even though each truncation retains a fixed gap. Our construction further demonstrates that gapless non-hydrodynamic modes \cite{GavassinoGapless:2024rck} are necessary, but not sufficient, for the emergence of superdiffusion. Whether they ultimately give rise to superdiffusion is determined by the coupling between the current and these long-lived modes. In particular, the same relaxation operator can give rise to distinct transport universality classes, which depends solely on the structure of the current coupling.

\subsection{A no-go theorem for anomalous transport}

We begin by establishing the exact relationship between the memory kernel and the spatial spreading of a conserved density. Consider the kinetic equation \eqref{diffusiongeneralnoneq}. After Fourier transforming in space, it becomes
\begin{equation}
\begin{split}
\partial_{t}\rho(k,t)&=-ik(\chi,\Psi_{\perp}(k,t)),\\
\partial_{t}\Psi_{\perp}(k,t)
&=-(\mathbb{H}_{\perp}+ik\mathbb{V}_{\perp})\Psi_{\perp}(k,t)
-ik\chi\rho(k,t).
\end{split}
\label{eq:diff fourier}
\end{equation}
We consider initial conditions, $\rho(k,0)=1$ and $\Psi_{\perp}(k,0)=0$. Solving the second equation of \eqref{eq:diff fourier}, and substituting this expression into the conservation law, we obtain the following exact equation
\begin{equation}
\partial_{t}\rho(k,t)=-k^{2}\int_{0}^{t}(\chi,e^{-u(\mathbb{H}_{\perp}+ik\mathbb{V}_{\perp})}\chi)\rho(k,t-u)\,du=-k^{2}\int_{0}^{t}\mathfrak{M}(k,u)\rho(k,t-u)\,du,
\label{eq:superdiff memory}
\end{equation}
Taking the Laplace transform of \eqref{eq:superdiff memory}, we obtain
\begin{equation}
\widetilde{\rho}(k,\omega)=\frac{1}{-i\omega+k^{2}\,\widetilde{\mathfrak{M}}(k,\omega)},
\label{eq:superdiff responserho}
\end{equation}
where $\widetilde{\mathfrak{M}}(k,\omega)=(\chi,[-i\omega+\mathbb{H}_{\perp}+ik\mathbb{V}_{\perp}]^{-1}\chi)$. Thus, the density response is completely determined by $\widetilde{\mathfrak{M}}(k,\omega)$.\footnote{We remark that $\widetilde{\rho}(k,\omega)$ is precisely the density Green's function associated with an initially localized density perturbation and vanishing initial non-hydrodynamic fluctuations in Fourier–Laplace space.} To make the connection with transport more explicit, let us define the second spatial moment of the density response as follows
\begin{equation}
\langle x^{2}(t)\rangle=-\left.\frac{\partial^{2}\rho(k,t)}{\partial k^{2}}\right|_{k=0}=2\int_{0}^{t}(t-u)\,\mathfrak{M}(u)\,du.
\label{eq:superdiff MSD}
\end{equation}
To obtain the above integral representation, we differentiate \eqref{eq:superdiff memory} twice with respect to $k$ and evaluate the result at $k=0$. Then, we integrate over time and interchange the order of integration, and we arrive at \eqref{eq:superdiff MSD}. Note that the above identity directly connects the microscopic relaxation dynamics to macroscopic spatial spreading. Now, it is transparent to see how different temporal structures of memory kernel produce distinct transport regimes. If $\mathfrak{M}(t)$ is integrable and finite ($0<\mathfrak{D}<\infty$), the system exhibits normal diffusion, with $\langle x^{2}(t)\rangle\sim 2\mathfrak{D}t$. On the other hand, if the memory kernel has a positive non-integrable algebraic tail, $\mathfrak{M}(t)\sim Ct^{-\alpha}$, $0<\alpha<1$, then equation \eqref{eq:superdiff MSD} gives
\begin{equation}
\langle x^{2}(t)\rangle\sim\frac{2C}{(1-\alpha)(2-\alpha)}
t^{2-\alpha}.
\end{equation}
This is superdiffusion. Finally, if the memory kernel does not decay and approaches a nonzero constant, $\mathfrak{M}(t)\rightarrow C>0$, the spreading becomes ballistic, $\langle x^{2}(t)\rangle\sim Ct^{2}$. Hence,  the structure of memory kernel determines the dynamical exponent.

We are now ready to formulate a no-go theorem.
\begin{theorem}[No-go theorem]
\label{thm:superdiffusion nogo}
Consider the kinetic theory \eqref{eq:kinetic} with a single non-propagating conserved scalar density and a bounded self-adjoint streaming operator $\mathbb{V}$. Let $\mathbb{H}_{\perp}$ be the non-hydrodynamic relaxation operator, and assume that $-\mathbb{H}_{\perp}$ generates a strongly continuous semigroup ($C_{0}$-semigroup) $T_{\perp}(t)=e^{-t\mathbb{H}_{\perp}}$ satisfying $\sup_{t\geq0}\|T_{\perp}(t)\|\leq B<\infty$. Suppose, furthermore, that $0\in\operatorname{Res}(\mathbb{H}_{\perp})$, $\chi\in\mathcal{H}_{\perp}$ and $\|\chi\|<\infty$. Then the second spatial moment satisfies
\begin{equation}
\langle x^{2}(t)\rangle=2\mathfrak{D}t-2\left(\chi,\mathbb{H}_{\perp}^{-2}[1-T_{\perp}(t)]\chi\right).
\label{eq:superdiff nogo identity}
\end{equation}
In particular, we have the following bound
\begin{equation}
\left|\langle x^{2}(t)\rangle-2\mathfrak{D}t\right|\leq2(1+B)\|\chi\|^{2}\|\mathbb{H}_{\perp}^{-1}\|^{2}=2(1+B)\|\chi\|^{2}\tau_{0}^{2}.
\label{eq:superdiff nogo bound}
\end{equation}
Consequently, whenever $\s_\perp$ is boundedly invertible and $-\s_\perp$ generates a uniformly bounded semigroup, the second moment satisfies $\langle x^2(t)\rangle=2\mathfrak{D}t+\mathcal{O}(1)$: spreading is either diffusive if $\mathfrak{D}>0$ or remains bounded if $\mathfrak{D}=0$. Thus, all forms of unbounded anomalous spreading, including subdiffusion, superdiffusion, ballistic transport, and logarithmically enhanced diffusion, are excluded.
\end{theorem}

\begin{proof}
The proof follows from the exact integrated-semigroup identity. Since $-\mathbb{H}_{\perp}$ generates $T_{\perp}(t)$, we have $\frac{d}{dt}T_{\perp}(t)=-\mathbb{H}_{\perp}T_{\perp}(t)$. Integrating between zero and $t$ gives
\begin{equation}
\mathbb{H}_{\perp}\int_{0}^{t}T_{\perp}(u)\,du=1-T_{\perp}(t).
\end{equation}
Because $0\in\operatorname{Res}(\mathbb{H}_{\perp})$, the inverse $\mathbb{H}_{\perp}^{-1}$ exists as a bounded operator. Hence, we obtain
\begin{equation}
\int_{0}^{t}T_{\perp}(u)\,du=\mathbb{H}_{\perp}^{-1}[1-T_{\perp}(t)].
\label{eq:superdiff integrated semigroup}
\end{equation}
Using $t-u=\int_{u}^{t}dv$ and changing the order of integration, we further obtain
\begin{equation}
\int_{0}^{t}(t-u)T_{\perp}(u)\,du=\int_{0}^{t}dv\int_{0}^{v}T_{\perp}(u)\,du=\int_{0}^{t}\mathbb{H}_{\perp}^{-1}[1-T_{\perp}(v)]\,dv=t\,\mathbb{H}_{\perp}^{-1}-\mathbb{H}_{\perp}^{-2}[1-T_{\perp}(t)].
\end{equation}
Taking the matrix element between $\chi$ and itself and using equation \eqref{eq:superdiff MSD} proves equation \eqref{eq:superdiff nogo identity}. Finally, since $\|1-T_{\perp}(t)\|\leq 1+B$, the second term in equation \eqref{eq:superdiff nogo identity} is uniformly bounded
\begin{equation}
2\left|\left(\chi,\mathbb{H}_{\perp}^{-2}[1-T_{\perp}(t)]\chi \right)\right|\leq 2(1+B)\|\chi\|^{2}\|\mathbb{H}_{\perp}^{-1}\|^{2}.
\end{equation}
This establishes equation \eqref{eq:superdiff nogo bound} and completes the proof.
\end{proof}

We remark that, in the kinetic theory considered here, the semigroup is contractive, so that $B=1$. In \eqref{eq:superdiff nogo identity}, $\mathfrak{D}$ stands for the full matrix element $(\chi,\mathbb{H}_{\perp}^{-1}\chi)$, which coincides with the real diffusivity for real kinetic data. Moreover, the relaxation operator guarantees that $\mathfrak{D}\geq 0$. Consequently, whenever $\mathfrak{D}>0$, the transport is necessarily diffusive, with $\langle x^{2}(t)\rangle=2\mathfrak{D}t+\mathcal{O}(1)$. The above theorem also establishes that a necessary condition for the emergence of unbounded anomalous spreading is the closure of the zero-frequency pseudospectral gap, $\Delta_{\mathrm{ps}}=0$, equivalently, the loss of bounded invertibility of $\mathbb{H}_{\perp}$ at zero.

Taken together, these results show that, for any finite $N$, the diffusivity remains finite and the transport is always asymptotically diffusive, even though $\mathfrak{D}_{N}$ can become arbitrarily large. However, we emphasize that the bound \eqref{eq:superdiff nogo bound} is not uniform in $N$. This is because $\|\mathbb{H}_{\perp}^{-1}\|$
can grow with $N$ up to the sharp upper bound
$\tau_g\cot(\pi/4N)\sim 4N\tau_g/\pi$,
even if the relaxation gap remains fixed. Therefore, taking the infinite-dimensional limit can fundamentally change the asymptotic dynamics. We now construct an explicit model realizing this possibility.

\subsection{The hidden gaplessness in the infinite-dimensional limit}

We introduce an internal relaxation depth $y\in[0,\infty)$ and consider the non-hydrodynamic subspace $\mathcal{H}_{\perp}=L^{2}([0,\infty),dy)$ (the stadium-wave model \cite{GavassinoHowAcausalEquaitons:2026fil}). The non-hydrodynamic degrees of freedom are square-integrable functions $f(y)$, with inner product $(f,g)=\int_{0}^{\infty}f^{*}(y)g(y)\,dy$. We define the relaxation operator by $\mathbb{H}_{\perp}=-\frac{1}{\tau}\partial_{y}$, with domain $H^{1}([0,\infty))$ and no boundary condition at $y=0$, and the corresponding translation semigroup \cite{EngelNagel2000} is explicitly given by $[T_{\perp}(t)f](y)=f(y+t/\tau)$. The physical meaning of the above dynamics is particularly transparent. The translation semigroup transports non-hydrodynamic perturbation along the internal coordinate toward the absorbing boundary at $y=0$, with characteristic velocity $\frac{dy}{dt}=-\frac{1}{\tau}$, where they are dissipated. Consequently, a perturbation initially localized around $y=y_{0}$ follows the trajectory $y(t)=y_{0}-\frac{t}{\tau}$ toward the absorbing boundary, reaching it after a relaxation time $t_{R}(y_0)=\tau y_{0}$. Thus, perturbations located deeper in the internal coordinate require progressively longer times to dissipate. Since the internal coordinate extends over the entire half-line $y\in[0,\infty)$, the relaxation times are unbounded. This mechanism provides the physical origin of the gapless relaxation spectrum.

One can show that the relaxation dynamics is contractive
\begin{equation}
\|T_{\perp}(t)f\|^{2}=\int_{0}^{\infty}|f(y+t/\tau)|^{2}\,dy=\int_{t/\tau}^{\infty}|f(z)|^{2}\,dz\leq \|f\|^{2}.
\end{equation}
Moreover, integration by parts gives $\operatorname{Re}(f,\mathbb{H}_{\perp}f)=|f(0)|^{2}/2\tau\geq0$. Thus, the relaxation operator is accretive and the model is consistent with the second law. Nevertheless, the dynamics is non-normal. Indeed, one can show that $T_{\perp}(t)T_{\perp}(t)^{\dagger}=1$ and $T_{\perp}(t)^{\dagger}T_{\perp}(t)=1_{[t/\tau,\infty)}$, where $1_{[t/\tau,\infty)}$ denotes the projection onto functions supported on $[t/\tau,\infty)$. These two operators are different for every $t>0$. Physically, this is reasonable since the adjoint evolution followed by the forward evolution will restore every state; however, the forward evolution followed by the adjoint evolution cannot recover the part of the original state that has already dissipated through the boundary.

We remark that the most important property of this model is that its
full infinite-dimensional relaxation operator is gapless \cite{GavassinoHowAcausalEquaitons:2026fil,1100709}, where the spectrum is $\sigma(\mathbb{H}_{\perp})=\{\lambda\in\mathbb{C}:\operatorname{Re}\lambda\geq0\}$. To see this, consider $f_{\lambda}(y)=e^{-\tau\lambda y}$. For $\operatorname{Re}\lambda>0$, this function belongs to $L^{2}([0,\infty))$ and satisfies $\mathbb{H}_{\perp}f_{\lambda}=\lambda f_{\lambda}$. Consequently, the spectrum contains eigenvalues arbitrarily close to zero. However, $\lambda=0$ is not an eigenvalue, since its formal eigenfunction is a constant $f_{0}(y)=1$, which does not belong to $L^{2}([0,\infty))$. Nevertheless, zero belongs to the spectrum. This can be demonstrated directly through \emph{approximate zero modes}. Let $f\in C_{c}^{\infty}((1,2))$ be normalized, and define a family of rescaled functions, $f_{L}(y)=L^{-1/2}f(y/L)$, where $L>0$ is a scaling parameter. Note that the support of $f_{L}$ is contained in $L<y<2L$. Thus, as $L$ increases, the perturbation moves farther from the absorbing boundary and becomes broader. Then, we can show
\begin{equation}
\|f_{L}\|=1,\quad
\|\mathbb{H}_{\perp}f_{L}\|=\frac{\|f'\|}{\tau L}
\longrightarrow0 \quad 
(L\rightarrow\infty).
\end{equation}
Thus, arbitrarily slowly relaxing non-hydrodynamic perturbations exist.

We observe that this construction provides an exact infinite-dimensional realization of the finite-dimensional matrix \eqref{rtacrazymodel}. To establish this connection, let us consider the orthonormal Laguerre basis
\begin{equation}
\phi_{j}(y)=\sqrt{2}(-1)^{j-1}e^{-y}L_{j-1}(2y),\quad j=1,2,\ldots,
\end{equation}
where $L_{j}$ denotes the standard Laguerre polynomial of degree $j$. Note that they satisfy $(\phi_{i},\phi_{j})=\delta_{ij}$. One can derive the following exact identity
\begin{equation}
    -\partial_{y}\phi_{j}=\phi_{j}+2\sum_{i=1}^{j-1}(-1)^{j-i}\phi_{i},
\end{equation}
which shows that the subspace spanned by the first $N$ basis functions is invariant under $\mathbb{H}_{\perp}$. The restriction of $\mathbb{H}_{\perp}$ to this subspace is precisely
\begin{equation}
\mathbb{H}_{\perp,N}=\frac{1}{\tau}
\begin{bmatrix}
1&-2&2&-2&\cdots\\
0&1&-2&2&\cdots\\
0&0&1&-2&\cdots\\
\vdots&&&\ddots&\ddots
\end{bmatrix}
=\frac{1}{\tau}(1-\mathbb{S}_{N})(1+\mathbb{S}_{N})^{-1},
\end{equation}
where $\mathbb{S}_{N}$ is the $N$-dimensional nilpotent shift matrix introduced in the previous section. Therefore, every finite-dimensional restriction has exactly the same eigenvalue $\sigma(\mathbb{H}_{\perp,N})=\{\tau^{-1}\}$, while the full infinite-dimensional operator satisfies $0\in\sigma(\mathbb{H}_{\perp,\infty})$.\footnote{We remark that for a normal relaxation operator, the spectral theorem gives $\|\mathbb{H}_{\perp,N}^{-1}\|=\operatorname{dist}(0,\sigma(\mathbb{H}_{\perp,N}))^{-1}$. Thus, a uniform relaxation gap in all finite-dimensional truncations ensures a uniformly bounded zero-frequency resolvent, which precludes the emergence of a gapless limit. Hence, such a hidden gapless limit relies essentially on non-normality.}

Finally, we remark that the analysis above shows that the gaplessness of the infinite-dimensional operator does not arise from eigenvalues of finite-dimensional truncations gradually approaching zero. Rather, it arises because the infinite-dimensional limit contains new spectral directions that characterize arbitrarily long-lived modes and cannot be captured by examining the eigenvalues of any fixed finite-dimensional truncation. We next investigate how these long-lived modes (gapless non-hydrodynamic modes) modify the transport universality class.

\subsection{The current coupling determines the transport universality class}

First of all, we remark that the existence of gapless non-hydrodynamic modes does not automatically imply superdiffusion. As a first (limiting) illustration, let us reconsider the original uniform-current model \eqref{rtacrazymodel} as $N\to\infty$. Its current coupling is $\chi_{N}=\frac{w}{\sqrt{N}}[1,1,1,1,...]^{T}$. Physically, this kind of coupling distributes a fixed total coupling strength equally among all $N$ non-hydrodynamic degrees of freedom, which allows the conserved current to probe an increasingly large hierarchy of relaxation times as $N$ grows. For every finite $N$, we have $\mathfrak{D}_{N}=Nw^{2}\tau$. The exact Laplace transform for the corresponding memory kernel is given by
\begin{equation}
    \widetilde{\mathfrak{M}}_{N}(s)=\frac{w^{2}}{s}\left[1-\frac{1-r^{N}}{2Ns\tau}\right],\quad
r=\frac{1-s\tau}{1+s\tau}.
\end{equation}
For fixed $\operatorname{Re}s>0$, we have $|r|<1$, and hence $\lim_{N\rightarrow\infty}\widetilde{\mathfrak{M}}_N(s)=w^2/s$. Taking the inverse Laplace transform gives $\mathfrak{M}_{\infty}(t)=w^{2}$, which implies the memory kernel does not decay at all. Substituting $\widetilde{\mathfrak{M}}_{\infty}(s)=w^{2}/s$ into \eqref{eq:superdiff responserho}, we obtain $\widetilde{\rho}_{\infty}(k,s)=
\frac{s}{s^{2}+w^{2}k^{2}}$. Then, taking the inverse Laplace transform gives $\rho_{\infty}(k,t)=\cos(wkt)$. Therefore, the density satisfies the wave equation $\partial_{t}^{2}\rho=w^{2}\partial_{x}^{2}\rho$ and its second moment grows \emph{ballistically} $\langle x^{2}(t)\rangle_{\infty}=w^{2}t^{2}$. 

Therefore, our original uniform-current model produces ballistic spreading, rather than superdiffusion, in the infinite-dimensional limit. Physically, this is natural because, in the limit $N\to\infty$, the uniform current coupling probes arbitrarily long-lived non-hydrodynamic modes, so that only a vanishing fraction is dissipated over any finite time interval, which leaves the overlap with the initial current unchanged.

To obtain superdiffusion, we must retain the same gapless relaxation operator but modify the current coupling so that the memory kernel has an algebraic tail. Let us consider the following current coupling
\begin{equation}
\chi(y)=w\sqrt{2p-1}(1+y)^{-p},\quad
\frac{1}{2}<p<1,
\end{equation}
and take $\mathbb{V}_{\perp}=0$. Note that the current can still couple to arbitrarily deep non-hydrodynamic degrees of freedom, but the coupling strength decays with $y$. The current vector has finite norm, since $\|\chi\|^{2}=w^{2}(2p-1)\int_{0}^{\infty}(1+y)^{-2p}\,dy=w^{2}$. Consequently, we obtain $\|\mathbb{V}\|=\|\chi\|=w\leq1$. Therefore, the resulting kinetic model remains causal and compatible with second law. Its equations of motion are
\begin{equation}
\begin{split}
    \partial_{t}\rho+\partial_{x}\int_{0}^{\infty}\chi(y)\Psi_{\perp}(y)\,dy=0,\\
\partial_{t}\Psi_{\perp}(y)-\frac{1}{\tau}\partial_{y}\Psi_{\perp}(y)=-\chi(y)\partial_{x}\rho.
\end{split}
\end{equation}
Now, we can calculate the memory kernel exactly
\begin{equation}
\mathfrak{M}(t)=(\chi,T_{\perp}(t)\chi)=\int_{0}^{\infty}\chi(y)\chi(y+t/\tau)\,dy=w^{2}(2p-1)\int_{0}^{\infty}\frac{dy}{(1+y)^{p}(1+y+t/\tau)^{p}}.
\end{equation}
Introducing $\alpha=2p-1\in (0,1)$, and setting $a=t/\tau$, $y=au$, we obtain
\begin{equation}
\mathfrak{M}(t)=w^{2}\alpha a^{-\alpha}\times\int_{0}^{\infty}
\frac{du}{(u+a^{-1})^{p}(1+u+a^{-1})^{p}}.
\end{equation}
Taking the long-time limit and using the dominated convergence theorem gives
\begin{equation}
\mathfrak{M}(t)\sim w^{2}\alpha\left(\frac{t}{\tau}\right)^{-\alpha}\int_{0}^{\infty}u^{-p}(1+u)^{-p}\,du=C_{p}\,t^{-\alpha},\quad 
C_{p}=w^2\alpha\,\mathrm{B}(1-p,\alpha)\tau^{\alpha},
\label{eq:superdiff memory kernel}
\end{equation}
where $\mathrm{B}(1-p,2p-1)$ is the standard Beta function. Since $\alpha\in(0,1)$, the memory kernel is non-integrable, $\int_{0}^{\infty}\mathfrak{M}(t)\,dt=\infty$. Hence, there is no finite asymptotic diffusivity. Substituting equation \eqref{eq:superdiff memory kernel} into \eqref{eq:superdiff MSD},
we obtain
\begin{equation}
\langle x^{2}(t)\rangle\sim 2C_{p}\int_{0}^{t}(t-u)u^{-\alpha}\,du=\frac{2C_{p}}{(1-\alpha)(2-\alpha)}t^{2-\alpha}\sim t^{\beta},
\end{equation}
where $\beta=2-\alpha\in(1,2)$. We have therefore constructed a superdiffusive hydrodynamics, with a continuously tunable transport exponent. Finally, we remark on the non-commutativity of the long-time and infinite-dimensional limits. Every finite-dimensional theory is asymptotically diffusive, whereas the limiting infinite-dimensional theory is superdiffusive, namely
\begin{equation}
\lim_{N\rightarrow\infty}\left[\lim_{t\rightarrow\infty}\frac{\langle x^{2}(t)\rangle_{N}}{t^{\beta}}\right]\neq
\lim_{t\rightarrow\infty}\left[\lim_{N\rightarrow\infty}
\frac{\langle x^{2}(t)\rangle_{N}}{t^{\beta}}\right],
\end{equation}
for the superdiffusive exponent $\beta$. Hence, the anomalous scaling is an infinite-dimensional effect.

The above construction reveals that the relaxation spectrum and the current coupling play fundamentally different roles. Specifically, the relaxation spectrum determines whether long-lived modes exist in the system, whereas $\chi$ determines whether these modes are visible to the conserved current. This distinction can be demonstrated particularly clearly by keeping the same gapless operator $\mathbb{H}_{\perp}=-\frac{1}{\tau}\partial_{y}$ and changing only the current coupling. 

First, let us consider the case where $\chi(y)$ has compact support, say $\chi(y)=0$ for $y>Y$, then $\mathfrak{M}(t)=\int_{0}^{\infty}\chi(y)\chi(y+t/\tau)\,dy=0$, $t>\tau Y$. Although the relaxation operator remains gapless, the current cannot probe arbitrarily long-lived modes. The memory kernel has finite temporal support, and its time integral gives $\mathfrak{D}=\tau\int_{0}^{\infty}dy\,\chi(y)\int_{y}^{\infty}\chi(z)\,dz=\frac{\tau}{2}\left(\int_{0}^{\infty}\chi\,dy\right)^{2}$. Hence, normal diffusion survives provided $\int_{0}^{\infty}\chi\,dy\neq0$. If instead $\int_{0}^{\infty}\chi\,dy=0$, the diffusivity vanishes and $\langle x^{2}(t)\rangle$ saturates at a finite value for $t>\tau Y$. A similar conclusion holds for algebraically decaying current coupling with sufficiently rapid decay. In particular, for $\chi(y)\propto(1+y)^{-p}$, $p>1$, the memory kernel has an integrable algebraic tail $\mathfrak{M}(t)\sim t^{-p}$ and the diffusivity remains finite. The marginal case $p=1$ is also instructive. Let us choose  $\chi(y)=w(1+y)^{-1}$, then we can evaluate the memory kernel
\begin{equation}
\mathfrak{M}(t)=w^{2}\frac{\log(1+t/\tau)}{t/\tau}
\sim w^{2}\tau\frac{\log(t/\tau)}{t}.
\end{equation}
The resulting spreading is $\langle x^{2}(t)\rangle\sim w^{2}\tau t\log^{2}(t/\tau)$. This is a marginal enhancement of diffusion, with logarithmic corrections. Finally, for $1/2<p<1$, the memory kernel is non-integrable and we recover the superdiffusion derived above. We summarize these results in Table \ref{tab:superdiff current}.

\begin{table}[t]
\centering
\begin{tabular}{c|c|c}
\hline
Current coupling $\chi(y)$ & Memory kernel $\mathfrak{M}(t)$ & Transport universality class \\ \hline
Compact support & Finite temporal support & Diffusion if $\int\chi\,dy\neq0$; bounded if $\int\chi\,dy=0$\\
$(1+y)^{-p}$, $p>1$ & Integrable algebraic tail & Diffusion\\
$(1+y)^{-1}$ & $\log(t)/t$ & $t\log^2t$\\
$(1+y)^{-p}$, $1/2<p<1$ & $t^{-(2p-1)}$ & $t^{3-2p}$\\ \hline
\end{tabular}
\caption{Different transport regimes obtained by changing only the current coupling $\chi(y)$ while keeping the same gapless non-normal relaxation operator $\mathbb{H}_{\perp}=-\tau^{-1}\partial_{y}$.}
\label{tab:superdiff current}
\end{table}

\section{Suppression of Diffusion and Emergence of Subdiffusion from Non-Normality}
\label{sec:subdiffusion}

In this section, we consider an opposite question: can non-normality suppress diffusion, and can it even produce genuine subdiffusion? First, we remark that the vanishing of the diffusivity does not necessarily imply subdiffusion. As established by our no-go theorem, if $\mathbb{H}_{\perp}$ remains boundedly invertible at zero frequency and its generated semigroup is uniformly bounded, then $\langle x^{2}(t)\rangle=2\mathfrak{D}t+\mathcal{O}(1)$. In particular, when $\mathfrak{D}=0$, the second moment remains bounded. Therefore, in what follows, we will carefully distinguish between three distinct phenomena: the complete suppression of ordinary diffusion, higher-order hydrodynamic relaxation, and genuinely growing subdiffusive spreading. We will show that non-normality provides distinct physical mechanisms for realizing all three phenomena.

\subsection{Normality, non-normality, and the suppression of diffusion}

We first contrast the mechanisms through which normal and non-normal relaxation operators can suppress diffusion. For a normal operator, we have the following spectral theorem
\begin{equation}
\mathfrak{D}=\operatorname{Re}(\chi,\mathbb{H}_{\perp}^{-1}\chi)=\int_{\sigma(\mathbb{H}_{\perp})}\frac{\operatorname{Re}{\lambda}}{|\lambda|^{2}}\,d\mu_{\chi}(\lambda),
\end{equation}
where $d\mu_{\chi}(\lambda)=d(\chi,E(\lambda)\chi)$ is the positive spectral measure induced by $\chi$, and $E(\lambda)$ is the projection-valued spectral measure. Physically, it answers how much weight of the relaxation modes is actually excited by $\chi$. Consequently, if the current couples to a strictly relaxing normal spectrum, which satisfies $\operatorname{Re}\lambda>0$, then every spectral contribution to the diffusivity is positive. Hence, for a normal relaxation operator $\mathbb{H}_{\perp}$ with gapped spectrum, $\chi \neq 0\Rightarrow \mathfrak{D}>0$. This implies that, although rapid oscillations can make the diffusivity arbitrarily small, complete cancellation is impossible as long as the current couples to a strictly relaxing normal spectrum.

Therefore, for normal relaxation operators, subdiffusive growth requires gapless spectra. Now we construct a toy model to demonstrate how a gapless spectrum yields subdiffusion; this toy model also shows that non-normality is not required to generate subdiffusion. Consider the following normal relaxation operator
\begin{equation}
\mathcal{H}_{\perp}=L^{2}((0,1),d\nu)\otimes\mathbb{C}^{2},
\quad
\mathbb{H}_{\perp}(\nu)=\nu
\begin{bmatrix}
0&-1\\
1&0
\end{bmatrix},
\label{eq:normal gapless operator}
\end{equation}
where the internal coordinate $\nu\in(0,1)$ labels a continuum of oscillation frequencies, and $\mathbb{H}_{\perp}(\nu)$ is simply a rotation generator. One can show this operator is skew-adjoint and hence normal, with $\sigma(\mathbb{H}_{\perp})=i[-1,1]$. The spectrum contains a continuum of oscillatory modes with arbitrarily small frequencies. We choose the current coupling $\chi(\nu)=\sqrt{c_{0}\nu^{1-\alpha}}[1,0]^{T}$, where $\alpha\in(0,1)$, $c_{0}>0$ with $c_{0}$ chosen such that $\|\chi\|\leq w$. The current couples to arbitrarily slow modes, coupling more weakly to modes with lower frequencies. Thus, we obtain
\begin{equation}
    \mathfrak{M}(t)=c_{0}\int^{1}_{0}\nu^{1-\alpha}\cos(\nu t)\,d\nu.
\end{equation}
Physically, each mode oscillates, and does not dissipate. However, different modes oscillate at different frequencies, so their phases gradually become uncorrelated due to \emph{dephasing}. Hence, the collective current correlation decays. Now, we can calculate the second moment
\begin{equation}
\langle x^{2}(t)\rangle=2c_{0}\int_{0}^{1}\frac{1-\cos(\nu t)}{\nu^{1+\alpha}}\,d\nu \sim\frac{c_{0}\pi}{\Gamma(1+\alpha)\sin(\pi\alpha/2)}t^{\alpha}.
\label{eq:normal subdiff msd}
\end{equation}
Thus, a normal operator can produce subdiffusive spreading. However, the physical mechanism is entirely different, since the decay of the current correlation results from dephasing among a continuum of oscillation frequencies accumulating at zero.

Next, we show that, for a non-normal relaxation operator, the diffusivity can approach zero even when all non-hydrodynamic eigenvalues remain strictly separated from the origin (with every non-hydrodynamic mode decaying exponentially).\footnote{Recall that this is impossible for normal relaxation operators.} To demonstrate this, we consider the following two-dimensional isospectral family
\begin{equation}
\mathbb{H}_{\perp,\epsilon}=
\begin{bmatrix}
\gamma-\epsilon&b_{\epsilon}\\
-b_{\epsilon}&\epsilon
\end{bmatrix},\quad
b_{\epsilon}^{2}=\Omega^{2}-\epsilon(\gamma-\epsilon),\quad
\chi=w
\begin{bmatrix}
1\\
0
\end{bmatrix},\quad
\mathbb{V}_{\perp}=0,
\end{equation}
where $\gamma>0$, $\Omega>\gamma/2$, and $0\leq\epsilon\leq\gamma/2$. One can show that the symmetric part $\mathbb{H}_{\mathrm{s},\epsilon}=(\mathbb{H}_{\perp,\epsilon}+\mathbb{H}_{\perp,\epsilon}^{\dagger})/2\geq0$. Hence, the model is compatible with second law. Now, we calculate the characteristic polynomial, $\det(\lambda-\mathbb{H}_{\perp,\epsilon})=\lambda^{2}-\gamma\lambda+\Omega^{2}$, which is independent of $\epsilon$. Consequently, every member of this family has exactly the same eigenvalues
\begin{equation}
\lambda_{\pm}=\frac{\gamma}{2}\pm i\sqrt{\Omega^{2}-\frac{\gamma^{2}}{4}}.
\end{equation}
Therefore, the relaxation gap is fixed at $\gamma/2$, independent of $\epsilon$. One can show $[\mathbb{H}_{\perp,\epsilon},\mathbb{H}_{\perp,\epsilon}^{\dagger}]=2b_{\epsilon}(2\epsilon-\gamma)\sigma_{x}$, where $\sigma_{x}$ is the standard Pauli-X matrix. Hence, at $\epsilon=\gamma/2$, the operator is normal. Away from this point, it becomes non-normal. The diffusivity of this model is given by
\begin{equation}
\mathfrak{D}_{\epsilon}=(\chi,\mathbb{H}_{\perp,\epsilon}^{-1}\chi)=\frac{w^{2}\epsilon}{\Omega^{2}}.
\label{eq:isospectral suppression D}
\end{equation}
Thus, by continuously deforming the normal operator into a non-normal one, we can suppress the diffusivity all the way to zero without changing the spectrum. We note that for $\epsilon=0$, the system essentially becomes a damped harmonic oscillator, which exhibits hypocoercive behavior \cite{villani2006hypocoercivity}. Nevertheless, the memory kernel still decays exponentially
\begin{equation}
\mathfrak{M}_{\epsilon}(t)=w^{2}e^{-\gamma t/2}\left[
\cos(\varpi t)+\frac{\epsilon-\gamma/2}{\varpi}\sin(\varpi t)\right],\quad \varpi=\sqrt{\Omega^{2}-\frac{\gamma^{2}}{4}}.
\end{equation}
Consequently, this model does not exhibit growing subdiffusion. For $\epsilon>0$, one has $\langle x^{2}(t)\rangle=2\mathfrak{D}_{\epsilon}t+\mathcal{O}(1)$, while at $\epsilon=0$ the no-go identity \eqref{eq:superdiff nogo identity} gives $\langle x^{2}(t)\rangle\rightarrow-2(\chi,\mathbb{H}_{\perp,0}^{-2}\chi)=\frac{2w^{2}}{\Omega^{2}}$. Therefore, at $\epsilon=0$ the diffusion is completely suppressed, but the spreading eventually arrests.

\subsection{Higher-order hydrodynamics with a gapped non-hydrodynamic spectrum}

In this subsection, we identify a mechanism for higher-order hydrodynamics in the presence of a strictly gapped non-hydrodynamic spectrum. We show that the leading diffusivity can vanish when the stationary current response lies in the kernel of $\mathbb{H}_{\mathrm{s}}$. Nevertheless, the full relaxation dynamics remains exponentially stable through hypocoercive coupling \cite{villani2006hypocoercivity}. Importantly, streaming at finite wavelength can couple this dissipation-free response to dissipative internal modes, which generates a positive fourth-order transport coefficient and a quartic hydrodynamic dispersion relation, $\omega(k)\sim -i\mathfrak{D}_{4}k^{4}$.
We remark that our mechanism does not require dipole conservation, as in fracton hydrodynamics \cite{Gromov_2020}, but instead relies on the non-normal geometry of relaxation operator.

To understand this mechanism, let us introduce $u=\mathbb{H}_{\perp}^{-1}\chi$, then the diffusivity is given by $\mathfrak{D}=\operatorname{Re}(\chi,\mathbb{H}_{\perp}^{-1}\chi)=(u,\mathbb{H}_{\mathrm{s}}u)$. Note that in the stationary, long-wavelength limit, we have $\mathbb{H}_{\perp}\Psi_{\perp}\simeq-\chi\partial_{x}\rho$. Thus, $\Psi_{\perp}\simeq-u\,\partial_{x}\rho$. So $u$ describes the stationary microscopic deformation generated by a density gradient. If $\mathfrak{D}=0$, then $\mathbb{H}_{\mathrm{s}}u=0$, $\mathbb{H}_{\perp}^{\dagger}u=-\chi$. Physically, stationary response to a density gradient lies entirely in a direction with zero instantaneous entropy production. However, for a non-normal operator, this direction can still be coupled to dissipative directions due to hypocoercivity, which allows the full non-hydrodynamic sector to relax even though the leading diffusivity vanishes.

Let us consider a spatially inversion-symmetric system, where $\widetilde{\mathfrak{M}}(k,s)$ is even in $k$. When $\mathfrak{D}=0$, one has $(\chi,\mathbb{H}_{\perp}^{-1}\chi)=(\mathbb{H}_{\perp}u,u)$, which is purely imaginary and therefore vanishes for real kinetic data; inversion symmetry removes the $\mathcal{O}(k)$ term $ik(u,\mathbb{V}_{\perp}u)$. Using $\mathbb{H}_{\perp}^{-\dagger}\chi=-u$ and expanding $\widetilde{\mathfrak{M}}(k,s)$ around $s=k=0$, we obtain
\begin{equation}
\widetilde{\mathfrak{M}}(k,s)=s\|u\|^{2}+\mathfrak{D}_{4}k^{2}+\mathcal{O}(s^{2},sk^{2},k^{4}),\quad \mathfrak{D}_{4}=\operatorname{Re}\left(\mathbb{V}_{\perp}u,\mathbb{H}_{\perp}^{-1}\mathbb{V}_{\perp}u\right)\geq0.
\label{eq:eq:quartic memory expansion}
\end{equation}
Substituting the above equation into \eqref{eq:superdiff responserho}, the hydrodynamic mode is given by $\omega(k)=-i\mathfrak{D}_{4}k^{4}+\mathcal{O}(k^{6})$. Now, let us understand the physical origin of the $k^{4}$ term. First, a density gradient excites the current vector $\chi$. The non-normal relaxation operator produces the stationary response $u$. This response lies in a non-dissipative direction, so ordinary diffusion vanishes. Spatial streaming acts on $u$, and produces $\mathbb{V}_{\perp}u$, which has a nonzero projection onto dissipative directions. Hence, the resulting transport appears at fourth order in momentum. Thus, non-normality allows higher-order hydrodynamics to coexist with a strictly relaxing, gapped non-hydrodynamic spectrum.

To illustrate this mechanism explicitly, we consider the following model
\begin{equation}
\begin{gathered}
\mathbb{H}_{\perp}=
\begin{bmatrix}
0&\Omega&0\\
-\Omega&\gamma&0\\
0&0&\eta
\end{bmatrix},\quad
\chi=\begin{bmatrix}
0\\
w\\
0
\end{bmatrix},\quad
\mathbb{V}_{\perp}=
\begin{bmatrix}
0&0&v\\
0&0&0\\
v&0&0
\end{bmatrix},
\end{gathered}
\end{equation}
where $\gamma,\eta>0$, $\Omega>\gamma/2$, and $\max(w,v)\leq1$. The symmetric part is $\mathbb{H}_{\mathrm{s}}=\operatorname{diag}(0,\gamma,\eta)\geq0$, while the antisymmetric part couples the first and second internal variables. Since these two parts do not commute, the relaxation operator is non-normal. One can show the non-hydrodynamic eigenvalues are $\lambda_{3}=\eta$, $\lambda_{\pm}=\frac{\gamma}{2}
\pm i\sqrt{\Omega^{2}-\frac{\gamma^{2}}{4}}$. Note that the non-hydrodynamic spectrum is separated from the imaginary axis by $\mathrm{min}(\eta,\frac{\gamma}{2})>0$, thus all non-hydrodynamic modes decay exponentially. On the other hand, the stationary response is $u=[-w/\Omega,0,0]^{T}$. Hence, we obtain $\mathfrak{D}=0$ and $\mathfrak{D}_{4}=\frac{w^{2}v^{2}}{\eta \Omega^{2}}$.

Finally, we emphasize that a $k^{4}$ hydrodynamic mode is \emph{not} equivalent to subdiffusion. To see this, consider the leading hydrodynamic equation $\partial_{t}\rho=-\mathfrak{D}_{4}\partial^{4}_{x}\rho$, whose Fourier-space solution is $\rho(k,t)=\exp\{-\mathfrak{D}_{4}k^{4}t\}$. Its real-space Green's function is not everywhere non-negative (and its second moment vanishes identically), so the characteristic length scale defined by $\mathfrak{D}_{4}k^{4}t\sim1$ cannot be identified with the width of a positive probability distribution. For this toy model, the no-go identity \eqref{eq:superdiff nogo identity} with $\mathfrak{D}=0$ gives $\langle x^{2}(t)\rangle\to -2(\chi,\mathbb{H}_{\perp}^{-2}\chi)=2\|u\|^{2}=\frac{2w^{2}}{\Omega^{2}}$. Thus, the system exhibits a quartic hydrodynamic relaxation mode, but its second-moment spreading remains bounded.

In conclusion, our construction provides a dynamical mechanism distinct from fracton hydrodynamics \cite{Gromov_2020} for realizing fracton-like hydrodynamic scaling with $z=4$. Our model possesses only the conventional scalar conservation law. The $k^4$ relaxation law does not originate from additional conservation laws, but rather from the non-normal geometry of the relaxation operator and the cancellation of the ordinary diffusivity.

\subsection{Genuine subdiffusion from a non-normal relaxation hierarchy}

We now turn to genuinely subdiffusive spreading, characterized by an unbounded second moment growing sublinearly in time, $\langle x^{2}(t)\rangle\sim Ct^{\alpha}$, $C>0$, $0<\alpha<1$. Recall our no-go theorem implies that this behavior requires the loss of bounded invertibility of $\mathbb{H}_{\perp}$ at zero. We will show that the translation generator introduced in the previous section provides precisely such a construction.

We retain exactly the same non-normal relaxation operator $\mathbb{H}_{\perp}=-\frac{1}{\tau}\partial_{y}$, with translation semigroup $[T_{\perp}(t)f](y)=f(y+t/\tau)$, and set $\mathbb{V}_{\perp}=0$. We introduce the following auxiliary profile
\begin{equation}
f(y)=C_{q}\frac{y}{(1+y)^{q+1}},\quad
0<q<\frac{1}{2},
\end{equation}
and choose the current coupling vector as its derivative
\begin{equation}
\chi(y)=f'(y)=C_{q}\frac{1-qy}{(1+y)^{q+2}},\quad
C_{q}=w\sqrt{\frac{(2q+3)(2q+1)}{q+1}}.
\end{equation}
Note that the current fluctuations remain finite, $\|\chi\|^{2}=\int_{0}^{\infty}|f'(y)|^{2}\,dy=w^{2}$. Moreover, since $f(0)=f(\infty)=0$, we have $\int_{0}^{\infty}\chi(y)\,dy=0$. Physically, the current is simultaneously coupled to a series of modes with different internal relaxation times, where a portion of these modes contributes positively to the current while another portion contributes negatively, and the total contributions of both parts happen to cancel out exactly.

The diffusivity can be evaluated directly
\begin{equation}
\mathfrak{D}=\int_{0}^{\infty}\mathfrak{M}(t)\,dt=\tau \int_{0}^{\infty}f'(y)\int_{y}^{\infty}f'(z)\,dz\,dy=\frac{\tau}{2}\left(\int_{0}^{\infty}\chi(y)\,dy\right)^{2}
=0
\end{equation}
Thus, the asymptotic diffusivity vanishes exactly. However, unlike the finite-dimensional isospectral model considered above, the memory kernel now possesses a long-time algebraic tail. To determine its asymptotic behavior, we introduce the time-dependent effective diffusivity $\mathfrak{D}_{\mathrm{eff}}(t)=\int_{0}^{t}\mathfrak{M}(u)\,du$. Let $a=t/\tau$, and we obtain
\begin{equation}
\mathfrak{D}_{\mathrm{eff}}(t)=\tau\int_{0}^{\infty}
f'(y)[f(y+a)-f(y)]\,dy=-\tau\int_{0}^{\infty}f(y)f'(y+a)\,dy,
\end{equation}
where we have integrated by parts and used the vanishing boundary contributions. For large $y$, we have $f(y)\sim C_{q}y^{-q}$ and $f'(y)\sim -C_{q}q\,y^{-q-1}$. Hence, for $t\gg \tau$, rescaling $y=az$ gives
\begin{equation}
\mathfrak{D}_{\mathrm{eff}}(t)\sim \tau C_{q}^{2}q\,a^{-2q}
\int_{0}^{\infty}z^{-q}(1+z)^{-q-1}\,dz=\tau C_{q}^{2}q\,\mathrm{B}(1-q,2q)\left(\frac{t}{\tau}\right)^{-2q}=A_{q}\,t^{\alpha-1},
\end{equation}
where $\alpha=1-2q\in(0,1)$ and $A_{q}=C_{q}^{2}q\,\mathrm{B}(1-q,2q)\tau^{1+2q}$. Combining this result with \eqref{eq:superdiff MSD}, we obtain
\begin{equation}
\langle x^{2}(t)\rangle\sim\frac{2A_{q}}{\alpha}t^{\alpha},\quad
0<\alpha<1.
\end{equation}
This is genuine subdiffusive growth. However, how robust is this subdiffusive behavior to a change in the current
coupling? Consider a small perturbation
$\chi_{\epsilon}=\chi+\epsilon\eta$, where $\eta$ is real and belongs
to $L^{1}\cap L^{2}$ on the half-line. Since
$\int_{0}^{\infty}\chi(y)\,dy=0$, the same calculation gives
\begin{equation}
\mathfrak{D}_{\epsilon}
=\frac{\tau}{2}\left(\int_{0}^{\infty}\chi_{\epsilon}(y)\,dy\right)^2
=\frac{\tau\epsilon^{2}}{2}
 \left(\int_{0}^{\infty}\eta(y)\,dy\right)^2 .
\end{equation}
Thus, any such perturbation that breaks the cancellation restores
diffusion at sufficiently late times, even though the relaxation
operator is unchanged. Hence, perturbations that preserve the cancellation
keep the diffusivity zero. In that case, the long-time tail of the
current memory still determines whether the second moment grows
subdiffusively or remains bounded.

It is instructive to consider the corresponding finite-dimensional interpretation. Let $\Pi_{N}$ denote the projection onto the first $N$ Laguerre functions introduced in the previous section, and we define $\chi_{N}=\Pi_{N}\chi$, $c_{j}=(\phi_{j},\chi)$. The corresponding finite-dimensional diffusivity is $\mathfrak{D}_{N}=\tau(\sum_{j=1}^{N}c_{j})^{2}$. Note that the partial sums have the asymptotic behavior $\sum_{j=1}^{N}c_{j}\sim C_{q}2^{-q-1/2}N^{-q}$. Consequently, we obtain
\begin{equation}
\mathfrak{D}_{N}\sim\tau C_{q}^{2}2^{-2q-1}N^{-2q}
\longrightarrow0.
\end{equation}
In conclusion, we establish a subdiffusive regime arising from an infinite-dimensional non-normal relaxation hierarchy. We emphasize that our mechanism is fundamentally different from previously known mechanisms leading to subdiffusion \cite{Gromov_2020, PhysRevLett.114.160401, PhysRevB.12.2455, METZLER20001, PhysRevLett.90.180602}. Here, subdiffusion is induced by non-normal relaxation and long-lived current anticorrelations. Our construction demonstrates that, as the dimension increases, the diffusivity progressively vanishes, even though every finite-dimensional truncation retains exactly the same strictly positive relaxation spectrum, $\{\tau^{-1}\}$. Consequently, every finite-dimensional system remains diffusive at sufficiently long times, whereas its infinite-dimensional limit exhibits subdiffusive behavior through an appropriately chosen current coupling.

\section{Summary and Outlook}

In this work, we have developed a unified framework for hydrodynamic transport in non-normal kinetic theories. Our results demonstrate how non-normality alters the temporal structure of the memory kernel, thereby fundamentally affecting hydrodynamic transport. We have shown that non-normality can parametrically enhance or suppress diffusion without closing the relaxation gap, and that the zero-frequency pseudospectral gap controls the guaranteed convergence domain of the hydrodynamic gradient expansion. Our no-go theorem establishes that, for uniformly bounded relaxation semigroups, unbounded anomalous spreading requires the closure of the zero-frequency pseudospectral gap, $\Delta_{\mathrm{ps}}=0$.

We have further identified the phenomenon of \emph{hidden gaplessness} in which an infinite-dimensional limit develops gapless non-hydrodynamic modes despite a uniformly gapped relaxation spectrum in every finite-dimensional truncation. In fact, in our construction, every truncation has the same single non-hydrodynamic relaxation eigenvalue, while the bound on the deviation of the second moment from $2\mathfrak{D}_{N}t$ grows with $N$. Hidden gaplessness thus explains how every finite truncation can obey the no-go theorem while its relaxation spectrum gives a misleading picture of long-time transport in the limit. This matters whenever one uses a finite set of relaxation modes to study the emergence of hydrodynamics because even if the relaxation gap stays fixed as more modes are included, the full theory can still support arbitrarily long-lived disturbances. Keeping the limiting relaxation operator fixed and changing only how the current couples to these disturbances, we obtain diffusive, superdiffusive, or subdiffusive spreading. Finally, we have demonstrated that non-normality can generate a hydrodynamic mode with quartic dispersion, $\omega(k)\sim-i\mathfrak{D}_4 k^4$ and this fracton-like $z=4$ scaling arises without conventional dipole conservation, even when the non-hydrodynamic spectrum remains gapped.

To understand how non-normality arises in physical systems, we have examined three examples in which reversible motion couples to dissipation: plasma oscillations in an ultrarelativistic conductor, flavor oscillations in a neutrino gas with flavor-dependent scattering, and coupled amplitude and phase fluctuations in a relativistic superfluid condensate in contact with a bath.

We end this work with several open questions and directions for future research:
\begin{enumerate}
    \item \textit{Microscopic realizations in interacting many-body systems.} An important open question is whether the mechanisms identified here can be realized robustly in genuinely interacting many-body systems without fine-tuning. For the subdiffusive mechanism discussed here, this raises a concrete
question: can a microscopic symmetry or conservation law protect the
cancellation $\int_{0}^{\infty}\chi(y)\,dy=0$ while the current memory
retains the long-time tail required for subdiffusion? In particular, it would be interesting to derive non-normal kinetic theories directly from microscopic (open) quantum dynamics and investigate their implications for hydrodynamic transport.

    \item \textit{Multiple conserved quantities and coupled hydrodynamic modes.} Our analysis focuses on a single conserved quantity. A natural extension is to consider systems with multiple conserved quantities, such as the quark-gluon plasma (see, e.g. \cite{Almaalol:2022pjc}), where the scalar memory kernel is replaced by a matrix-valued memory kernel $\mathfrak{M}_{ab}(t)=(\chi_{a},e^{-\mathbb{H}_{\perp}t}\chi_{b})$. Understanding how non-normal relaxation and cross-correlations between different currents determine the infrared scaling of the resulting transport matrix may reveal novel universality classes. It would also be interesting to extend this framework to higher spatial dimensions and anisotropic transport.

    \item \textit{Nonlinear fluctuating hydrodynamics.} The present work is based on linearized kinetic equations. In lower dimensional interacting many-body systems, however, nonlinear couplings between hydrodynamic modes generate long-time tails and can substantially modify transport universality. An important open question is how non-normality competes with nonlinear hydrodynamic fluctuations, potentially leading to predictions that depart from conventional nonlinear fluctuating hydrodynamics.
\end{enumerate}

We hope to report on progress on these fronts soon.

\section*{Acknowledgements} We thank Alexandre Serantes for sharing with L.G., prior to publication, his result that the covariantly stable polynomial spectral curve of a linearized theory with finitely many degrees of freedom can be realized by a system of the form \eqref{eq:kinetic}, with $\V$ self-adjoint, $\|\V\|\leq 1$, and $\s$ generally non-normal. This result subsequently appeared in Ref.~\cite{serantes2026rigorousboundstransporthydrodynamic}. L.G. is supported by a MERAC Foundation prize grant, an Isaac Newton Trust grant, and funding from the Cambridge Centre for Theoretical Cosmology. J.N. and Z.-L.Z. are partly supported by the U.S. Department of Energy, Office of Science, Office of Nuclear Physics under Award No. DE-SC0023861. The authors acknowledge the use of ChatGPT 6.2 Astra (OpenAI) and Claude Opus 5.5 (Anthropic), through the Claude Science research environment made available under Anthropic's Claude Team plan for scientists, for assistance with numerical coding, literature searches, and checking derivations, after they were originally performed independently by the authors.

\bibliography{Biblio}

\end{document}